\documentclass[11pt]{article}
\usepackage[left=1in, right=1in, top=1in, bottom=1in]{geometry}
\usepackage{CJK}
\usepackage{latexsym,bm}
\usepackage{xypic}
\usepackage{amsmath}
\usepackage{wasysym}
\usepackage{indentfirst}
\usepackage{amssymb}
\usepackage{dsfont}
\usepackage{amsthm}
\usepackage{hyperref}
\usepackage{array}
\begin{document}
\newcommand{\fr}[2]{\frac{\;#1\;}{\;#2\;}}
\newtheorem{theorem}{Theorem}[section]
\newtheorem{lemma}{Lemma}[section]
\newtheorem{proposition}{Proposition}[section]
\newtheorem{corollary}{Corollary}[section]
\newtheorem{conjecture}{Conjecture}[section]
\newtheorem{remark}{Remark}[section]
\newtheorem{definition}{Definition}[section]
\newtheorem{example}{Example}[section]
\newtheorem{notation}{Notation}[section]
\numberwithin{equation}{section}
\newcommand{\Aut}{\mathrm{Aut}\,}
\newcommand{\CSupp}{\mathrm{CSupp}\,}
\newcommand{\Supp}{\mathrm{Supp}\,}
\newcommand{\rank}{\mathrm{rank}\,}
\newcommand{\col}{\mathrm{col}\,}
\newcommand{\len}{\mathrm{len}\,}
\newcommand{\leftlen}{\mathrm{leftlen}\,}
\newcommand{\rightlen}{\mathrm{rightlen}\,}
\newcommand{\length}{\mathrm{length}\,}
\newcommand{\bin}{\mathrm{bin}\,}
\newcommand{\wt}{\mathrm{wt}\,}
\newcommand{\whom}{\mathrm{whom}\,}
\newcommand{\Wt}{\mathrm{Wt}\,}
\newcommand{\diff}{\mathrm{diff}\,}
\newcommand{\lcm}{\mathrm{lcm}\,}
\newcommand{\GL}{\mathrm{GL}\,}
\newcommand{\SJ}{\mathrm{SJ}\,}
\newcommand{\LG}{\mathrm{LG}\,}
\newcommand{\bij}{\mathrm{bij}\,}
\newcommand{\dom}{\mathrm{dom}\,}
\newcommand{\fun}{\mathrm{fun}\,}
\newcommand{\SUPP}{\mathrm{SUPP}\,}
\newcommand{\supp}{\mathrm{supp}\,}
\newcommand{\End}{\mathrm{End}\,}
\newcommand{\Hom}{\mathrm{Hom}\,}
\newcommand{\ran}{\mathrm{ran}\,}
\newcommand{\row}{\mathrm{row}\,}
\newcommand{\Mat}{\mathrm{Mat}\,}
\newcommand{\rk}{\mathrm{rk}\,}
\newcommand{\rs}{\mathrm{rs}\,}
\newcommand{\piv}{\mathrm{piv}\,}
\newcommand{\Tr}{\mathrm{Tr}\,}
\newcommand{\perm}{\mathrm{perm}\,}
\newcommand{\rsupp}{\mathrm{rsupp}\,}
\newcommand{\inv}{\mathrm{inv}\,}
\newcommand{\orb}{\mathrm{orb}\,}
\newcommand{\id}{\mathrm{id}\,}
\newcommand{\soc}{\mathrm{soc}\,}
\newcommand{\dist}{\mathrm{dist}\,}
\newcommand{\unit}{\mathrm{unit}\,}
\newcommand{\word}{\mathrm{word}\,}
\newcommand{\Sym}{\mathrm{Sym}\,}
\newcommand{\Jac}{\mathrm{Jac}\,}
\newcommand{\srk}{\mathrm{srk}\,}
\newcommand{\minsrk}{\mathrm{minsrk}\,}

\renewcommand{\thefootnote}{\fnsymbol{footnote}}

\title{A Reflexive Partition Approach to Two-Weight Codes}
\author{Yang Xu$^1$\,\,\,\,\,\,Yidan Chen$^2$\,\,\,\,\,\,Haibin Kan$^{1,3}$\,\,\,\,\,\,Guangyue Han$^4$}

\maketitle

\renewcommand{\thefootnote}{\fnsymbol{footnote}}

\footnotetext{\hspace*{-6mm} \begin{tabular}{@{}r@{}p{16cm}@{}}
&This work has been supported by the National and Local Joint Laboratory of Cyberspace Security Technology (No. NLCS-202512-003).\\
$^1$ & Shanghai Key Laboratory of Intelligent Information Processing, College of Computer Science and Artificial Intelligence, Fudan University,
Shanghai 200433, China.\\
&Shanghai Engineering Research Center of Blockchain, Shanghai 200433, China. {xuyyang@fudan.edu.cn, hbkan@fudan.edu.cn}\\
$^2$ & National and Local Joint Laboratory of Cyberspace Security Technology, Zhengzhou, China. {robing@126.com}\\
$^3$ & Yiwu Research Institute of Fudan University, Yiwu City, Zhejiang 322000, China. \\
$^4$ & Department of Mathematics, Faculty of Science, The University of Hong Kong, Pokfulam Road, Hong Kong, China. {ghan@hku.hk} \\
\end{tabular}}

\vskip 3mm

{\hspace*{-6mm}{\bf Abstract}---In this paper, we develop a partition approach for studying homogeneous two-weight codes over finite Frobenius rings. We explicitly characterize all two-weight codes whose partitions of codewords induced by homogeneous weight are reflexive (or equivalently, two-weight codes which yield strongly regular graphs). We also show that a defining set yields a two-weight code if and only if it induces a reflexive partition, whose dual partition yields defining sets for dual two-weight codes. Based on these reflexive partitions, we recover known relations and derive new ones between parameters of a two-weight code and those of its dual two-weight code in a unified way. Specializing to two-weight Hamming metric codes over finite fields, we establish equivalence relations between bounds of non-zero weights of a two-weight code and minimality of its dual two-weight code, and prove (with a very mild additional assumption) that for any two-weight code obtained from an invariant defining set $D$, either $D$ or its complement yields a minimal two-weight code which satisfies the Ashikhmin-Barg condition; in addition, we derive weight distributions and $(r)$-minimality of a general class of two-weight codes. Finally, we obtain new two-weight codes from partitions induced by Hamming weight and rank weight, and revisit two-weight codes induced by multiplicative subgroups of finite fields from a partition perspective. For all these codes, we determine their weight distributions and $(r)$-minimality. Interestingly, Hamming partitions of modules over a ring of cardinality $4$ are of particular interest for two-weight codes.

\section{Introduction}
A Hamming metric linear code over a finite field $\mathbb{F}$ is said to be a two-weight code if it has exactly two non-zero Hamming weights. In the early 1970s, Delsarte showed in \cite{18} that a projective two-weight code (i.e., a two-weight code where any two distinct columns of its generator matrix are linearly independent) is associated with a strongly regular graph, and the difference of the two non-zero weights $w_1,w_2$ is divisible by each of $w_1$, $w_2$ and a power of the characteristic of $\mathbb{F}$. Later, it has been shown in Calderbank and Kantor \cite{12} that projective two-weight codes can be characterized by various objects from combinatorics, finite geometry and algebra including projective sets, strongly regular graphs, rank $3$ groups, partial different sets (see \cite{33}) and association schemes (see \cite{19}), from which various constructions and characterization theorems of projective two-weight codes have been established. In Boyvalenkov, Delchev, Zinoviev and Zinoviev \cite{6}, among others, the authors classified all two-weight codes with non-zero weights $d$ and $d+1$ (also see \cite{31}). In \cite{29}, Hyun and Hu established a general recursive construction of projective two-weight codes. More recently in \cite{30}, Huang, Liao, Mesnager, Tang and Yan presented a linear algebra approach based on weight functions for studying projective codes. Among others, the authors gave a more precise description of the recursive construction of projective two-weight codes, established various relations among parameters, and gave a general necessary and sufficient condition for a projective two-weight code to be extendable. We refer the reader to \cite{7,15,16,40,49} for recent constructions of two-weight codes from exponential sums and cyclic codes as well as extensions of two-weight codes in the context of non-linear codes and rank metric codes.

Two-weight codes have important applications in secret sharing. In \cite{20}, Ding and Ding constructed a class of two-weight codes from certain subsets of finite fields and further explored the secret sharing schemes based on these codes. The access structure of these schemes can be completely determined as the Hamming support of every non-zero codeword is minimal. Such codes are referred to as minimal codes (see Section 2.3 for more details), a class of linear codes which have been extensively explored since the 1990s due to their applications in secret sharing and secure two-party computation (see \cite{13,34}) as well as their interesting algebraic, combinatorial and geometric properties (see \cite{1,3,5,14,42,46,47} and references therein). In this paper, we will show that a large number of two-weight codes are minimal (see Sections 4.3, 4.4 and Section 5 for more details), and hence will have potential applications in the aforementioned scenarios. Furthermore, we obtain two-weight codes satisfying a stronger property called $r$-minimal (see, e.g., \cite{5,14,46} and Section 2.3).

Generalizing codes over fields, codes over finite Frobenius rings have become a topic of great interest in the last two decades (see, e.g., \cite{4,9,24,26,27,44} and references therein). Vectors over a finite Frobenius ring can be endowed with homogeneous weight, which extends Hamming weight defined for vectors over a field (see \cite{9,21,23}). A number of results established for two-weight Hamming metric codes over fields have been extended and generalized to homogeneous two-weight linear codes over finite Frobenius rings. In \cite{8}, Byrne, Greferath and Honold proved that a regular projective two-weight code gives rise to a strongly regular graph, and they also gave constructions of two-weight codes over finite chain rings. In \cite{28}, Honold further generalized counterpart results in \cite{8} to a wider class of codes called modular codes, and also characterized the dual two-weight code obtained from a proper modular code (proper means that every non-zero codeword has non-zero homogeneous weight). In \cite{10}, among others, Byrne, Kiermaierb and Sneyda proved that the difference of the two non-zero weights $w_1,w_2$ of a proper, regular projective two-weight code $C$ is divisible by each of $w_1$, $w_2$ and $|C|$, generalizing Delsarte's result for codes over fields. In \cite{11}, further generalizing \cite{10}, Byrne and Sneyda gave a necessary and sufficient condition for a proper two-weight code to yield a strongly regular graph in terms of the distance matrix of a code, and, among others, they gave a construction of modular two-weight codes arising from unions of submodules, which leads to non-trivial strongly regular graphs and orthogonal arrays. In \cite{39}, Shi, Honold, Sol\'{e}, Qiu, Wu and Sepasdar classified all regular projective two-weight codes over $\mathbb{Z}_{p^{m}}$ whose generator matrices do not have three linearly dependent columns, which extended Calderbank's classification of projective two-weight codes over finite fields with dual distance at least $4$ (see [12, Theorem 12.1]).

In this paper, building on the framework proposed in \cite{9,22}, we develop a partition approach for studying homogeneous two-weight codes over finite Frobenius rings. Our main tool is the notion of reflexive partition (see Section 2.1 for more details). Reflexive partitions are partitions of finite abelian groups which coincide with their bi-duals, and were proposed by Gluesing-Luerssen in \cite{22} (also see a similar notion introduced in \cite{9,48}). Naturally arising in various weights, metrics and other coding-theoretic settings, reflexive partitions have become an important tool for studying algebraic and combinatorial properties of codes including MacWilliams identities (see \cite{22,25,38,43,45}), MacWilliams extension property (see \cite{4,24}), linear programming bounds (see \cite{9}) and homogeneous weight (see \cite{21,23}). Our starting point is that a homogeneous two-weight code obtained from a defining set can be characterized by a reflexive partition of cardinality $3$, and moreover, the dual partition naturally gives rise to dual two-weight codes. \vspace*{1mm}

The main contributions of the paper can be summarized as follows:\vspace*{1mm}

{\bf{(1)}}\,\,We explicitly characterize all homogeneous two-weight linear codes over finite Frobenius rings whose partitions of codewords induced by homogeneous weight are reflexive (Theorem 4.2, Propositions 4.1 and 4.2), and show that a code obtained from an invariant defining set $B$ is a two-weight code if and only if $B$ yields a reflexive partition (Theorem 4.1, Corollary 4.1). Leveraging the link between reflexive partitions and strongly regular graphs, Theorem 4.2 and Propositions 4.1, 4.2 also characterize all two-weight linear codes which yield strongly regular graphs. Our results can be regarded as a more explicit form of counterpart results established for proper codes in \cite{11}, and also generalize counterpart results for modular codes in \cite{28};\vspace*{1mm}

{\bf{(2)}}\,\,For two-weight Hamming metric codes over finite fields, we establish equivalence relations between bounds of non-zero weights of a two-weight code and minimality of its dual two-weight code (Theorem 4.3), and prove with very mild additional assumption that for any two-weight code with an invariant defining set $D$, at least one of $D$ and its complement yields a minimal two-weight code which satisfies the Ashikhmin-Barg condition (Theorem 4.5); in addition, we derive weight distributions and $(r)$-minimality of a general class of two-weight codes (Theorem 4.4). These results show that a very large number of two-weight codes are $(r)$-minimal, suggesting potential applications of these codes in scenarios including secret sharing and secure two-party computation;\vspace*{1mm}

{\bf{(3)}}\,\,We obtain new two-weight codes (both over rings and fields) from partitions induced by parity of Hamming weight (Theorem 5.1, Corollaries 5.1 and 5.2), and two-weight codes from partitions of matrix spaces with $2$ rows and $n$ columns induced by rank weight (Theorem 5.2). We also revisit two-weight codes obtained from multiplicative subgroups of finite fields from a partition perspective, and give additional information on their $(r)$-minimality (Theorem 5.3). These results indicate that reflexive partitions can be a useful source for obtaining new minimal two-weight codes.\vspace*{1mm}

The rest of the paper is organized as follows. In Section 2, we give some preliminaries for reflexive partitions (Section 2.1), codes over Frobenius rings endowed with homogeneous weight (Section 2.2) and $r$-minimal codes (Section 2.3). In Section 3, in the context of two-weight codes and reflexive partitions, we introduce the notion of two-weight subsets of finite abelian groups (Definition 3.1). Roughly speaking, a two-weight subset together with its complement forms a reflexive partition, and is used throughout the following sections. In Section 3.1, we collect some basic properties of two-weight subsets; in Section 3.2, we compute the Krawtchouk coefficients of a partition induced by a two-weight subset and those of its dual partition. In Section 4.1, we leverage the link between two-weight subsets and homogeneous two-weight linear codes over finite Frobenius rings, and classify all homogeneous two-weight codes whose partitions of codewords induced by homogeneous weight are reflexive. In Section 4.2, we apply results in Section 3.2 to homogeneous two-weight codes and their dual two-weight codes, and derive various relations among parameters. In Sections 4.3 and 4.4, we apply results in Section 4.2 and characterize the $(r)$-minimality of two-weight Hamming metric codes over finite fields. In Section 5, we study two-weight codes obtained from partitions induced by Hamming weight (Section 5.1), rank weight (Section 5.2) and multiplicative subgroups of finite fields (Section 5.3).

\section{Preliminaries}

\subsection{Reflexive partitions of finite abelian groups}
For a finite set $E$, a \textit{partition} of $E$ is a collection of nonempty and disjoint subsets of $E$ whose union is $E$. Consider a partition $\Gamma$ of $E$. For any $u,v\in E$, we write $u\sim_{\Gamma}v$ if $u$ and $v$ belong to the same member of $E$. For two partitions $\Gamma,\Psi$ of $E$, we say that \textit{$\Gamma$ is finer than $\Psi$}, if for any $u,v\in E$, $u\sim_{\Gamma}v$ implies $u\sim_{\Psi}v$.

Let $G$ and $H$ be finite abelian groups, and let $f:G\times H\longrightarrow \mathbb{C}^{*}$ be a \textit{pairing}, i.e., for any $a,c\in G$ and $b,d\in H$, it holds that $f(ac,b)=f(a,b)f(c,b)$, $f(a,bd)=f(a,b)f(a,d)$ (see [37, Definition 11.7]). For any $C\subseteq G$ and $D\subseteq H$, define $C^{\ddagger}\leqslant H$ and $^{\ddagger}D\leqslant G$ as
\begin{equation}C^{\ddagger}\triangleq\{b\in H\mid \forall~a\in C:f(a,b)=1\},~{^{\ddagger}D}\triangleq\{a\in G\mid \forall~b\in D:f(a,b)=1\}.\end{equation}
We further assume that $f$ is \textit{non-degenerate}, i.e., $G^{\ddagger}=\{1_{H}\}$, ${^{\ddagger}H}=\{1_{G}\}$ (see [37, Definition 11.7]). Note that the non-degenerate condition implies that $G\cong H$ as groups, and conversely, $G\cong H$ implies the existence of such a non-degenerate pairing (see [37, Lemma 11.8]).

We begin by collecting some basic facts. The proof of the following lemma is straightforward and hence omitted.

\setlength{\parindent}{0em}
\begin{lemma}
{\bf{(1)}}\,\,For any $a\in G$, $b\in H$, we have $|f(a,b)|=1$ and $f(a^{-1},b)=f(a,b^{-1})=\overline{f(a,b)}$.

{\bf{(2)}}\,\,Let $B\subseteq H$, and let $\pi(b)\in\mathbb{R}^{+}$ for all $b\in B$. Then, for any $a\in G$, we have $|\sum_{b\in B}f(a,b)\pi(b)|\leqslant\sum_{b\in B}\pi(b)$; moreover, $\sum_{b\in B}f(a,b)\pi(b)=\sum_{b\in B}\pi(b)$ if and only if $a\in{^{\ddagger}B}$.

{\bf{(3)}}\,\,We have $\sum_{b\in D}f(a,b)=0$ for all $D\leqslant H$ and $a\in G-{^{\ddagger}D}$, and $\sum_{c\in A}f(c,d)=0$ for all $A\leqslant G$ and $d\in H-{A^{\ddagger}}$. Moreover, for any $a\in G-\{1_G\}$ and $B\subseteq H-\{1_H\}$, we have
\begin{equation}\sum_{b\in (H-\{1_H\})-B}f(a,b)=-1-\sum_{b\in B}f(a,b).\end{equation}
\end{lemma}

\setlength{\parindent}{2em}
Now let $\Gamma$ be a partition of $H$, and let $\Lambda$ be a partition of $G$. The \textit{left dual partition of $\Gamma$ with respect to $f$}, denoted by $\textbf{\textit{l}}(\Gamma)$, is the partition of $G$ such that for any $a,c\in G$, $a\sim_{\textbf{\textit{l}}(\Gamma)}c$ iff
\begin{equation}\forall~B\in\Gamma:\sum_{b\in B}f(a,b)=\sum_{b\in B}f(c,b).\end{equation}
When $\Lambda$ is finer than $\textbf{\textit{l}}(\Gamma)$, the \textit{left generalized Krawtchouk matrix of $(\Lambda,\Gamma)$ with respect to $f$} is defined as $\rho:\Lambda\times\Gamma\longrightarrow \mathbb{C}$, where for any $(A,B)\in\Lambda\times\Gamma$,
\begin{equation}\text{$\rho(A,B)=\sum_{b\in B}f(a,b)$ for any chosen $a\in A$.}\end{equation}
Similarly, the \textit{right dual partition of $\Lambda$ with respect to $f$}, denoted by $\textbf{\textit{r}}(\Lambda)$, is the partition of $H$ such that for any $b,d\in H$, $b\sim_{\textbf{\textit{r}}(\Lambda)}d$ iff $\sum_{a\in A}f(a,b)=\sum_{a\in A}f(a,d)$ for all $A\in\Lambda$. When $\Gamma$ is finer than $\textbf{\textit{r}}(\Lambda)$, the \textit{right generalized Krawtchouk matrix of $(\Lambda,\Gamma)$ with respect to $f$} is defined as $\varepsilon:\Lambda\times\Gamma\longrightarrow \mathbb{C}$, where $\varepsilon(A,B)=\sum_{c\in A}f(c,d)$ for any chosen $d\in B$.

Now we recall the definition of reflexive partitions.

\setlength{\parindent}{0em}
\begin{definition}(see [22, Definition 2.1])
{$\Gamma$ is said to be reflexive if $\Gamma=\textbf{\textit{r}}(\textbf{\textit{l}}(\Gamma))$.
}
\end{definition}

\setlength{\parindent}{2em}
Reflexive partitions naturally arise in various coding-theoretic settings, and have become a useful tool for studying algebraic and combinatorial properties of codes (see, e.g., \cite{4,9,21,22,23,24,25,38,43,45,48} and references therein). In the following example, we collect three classes of reflexive partitions which will be used in the following sections.

\setlength{\parindent}{0em}
\begin{example}{\bf{(1)}}\,\,(Partitions induced by Hamming weight, see [22, Example 2.3 (c)] and [38, Example 36]) Let $\Omega$ be a nonempty finite set with $|\Omega|=n$, $q\in\mathbb{Z}^{+}$, $(H_{i}\mid i\in \Omega)$ be a family of finite abelian groups such that $|H_{i}|=q$ for all $i\in \Omega$, and let $Y=\prod_{i\in \Omega}H_{i}$. For any $\beta\in Y$, let $\wt(\beta)\triangleq|\{i\in\Omega\mid \beta_i\neq1_{H_{i}}\}|$ denote the Hamming weight of $\beta$. For any $i\in \Omega$, fix a non-degenerate pairing $\pi_{i}:H_{i}\times H_{i} \longrightarrow \mathbb{C}^{\ast}$. Define $f:Y\times Y\longrightarrow \mathbb{C}^{\ast}$ as $f(\alpha,\beta)=\prod_{i\in \Omega}\pi_{i}(\alpha_{i},\beta_{i})$. Then, for any $\alpha\in Y$ with $s\triangleq\wt(\alpha)$ and any $m\in\{0,1,\dots,n\}$, it holds that
\begin{equation}\sum_{(\beta\in Y,\wt(\beta)=m)}f(\alpha,\beta)=\sum_{i=0}^{m}(-1)^{i}(q-1)^{m-i}\binom{s}{i}\binom{n-s}{m-i}.\end{equation}
Consequently, the partition of $Y$ induced by Hamming weight is reflexive, whose left dual partition with respect to $f$ is itself.

{\bf{(2)}}\,\,(Partitions induced by rank weight, see [25, Section 2] and [38, Example 39]) Let $\mathbb{F}$ be a finite field with $|\mathbb{F}|=q$, $m,n\in\mathbb{Z}^{+}$, $Y\triangleq\Mat_{(m,n)}(\mathbb{F})$ denote the set of all the matrices over $\mathbb{F}$ with $m$ rows and $n$ columns, and let $\langle~,~\rangle:Y\times Y\longrightarrow \mathbb{F}$ denote the standard inner product, i.e., $\langle\alpha,\beta\rangle=\sum_{i=1}^{m}\sum_{j=1}^{n}\alpha_{(i,j)}\beta_{(i,j)}$. For any $\alpha\in Y$, let $\rank(\alpha)$ denote the rank of $\alpha$. Moreover, let $\chi$ be a non-trivial additive character of $\mathbb{F}$. Then, $\chi\circ\langle~,~\rangle$ is a non-degenerate pairing. For any $\alpha\in Y$ with $s\triangleq\rank(\alpha)$ and any $t\in\{0,1,\dots,m\}$, it holds that
\begin{equation}\sum_{(\beta\in Y,\rank(\beta)=t)}\chi(\langle\alpha,\beta\rangle)=\sum_{i=0}^{t}(-1)^{t-i}q^{ni+\binom{t-i}{2}}\begin{bmatrix}m-i\\t-i\end{bmatrix}\begin{bmatrix}m-s\\i\end{bmatrix},\end{equation}
where $\begin{bmatrix}b\\a\end{bmatrix}$ denotes the $q$-binomial coefficient (see [41, Section 1.7, Page 62]), which is equal to the number of all the $a$-dimensional $\mathbb{F}$-subspaces of $\mathbb{F}^{b}$. Consequently, the partition of $Y$ induced by rank weight is reflexive, whose left dual partition with respect to $\chi\circ\langle~,~\rangle$ is itself.

{\bf{(3)}}\,\,(Partitions induced by chains of subgroups, see [48, Theorem 6] and [38, Corollary 31]) Let $s\in\mathbb{Z}^{+}$, and let $\{1_H\}=B_0\subsetneqq B_1\subsetneqq\cdots\subsetneqq B_s=H$ be a chain of subgroups of $H$. Then, $\{B_0,B_1-B_0,B_2-B_1,\dots,B_s-B_{s-1}\}$ is a reflexive partition of $H$, whose left dual partition with respect to $f$ is given by $\{{^{\ddagger}B_s},{^{\ddagger}B_{s-1}}-{^{\ddagger}B_s},\dots,{^{\ddagger}B_{0}}-{^{\ddagger}B_1}\}$.
\end{example}

\setlength{\parindent}{2em}
We note that for a partition $\Gamma$ of $H$, $\textbf{\textit{r}}(\textbf{\textit{l}}(\Gamma))$ does not rely on the choice of the non-degenerate pairing (see [45, Section II.A]), and hence the reflexivity of $\Gamma$ is independent of the pairing $f$. In fact, it has been proven in [48, Theorem 1] (also see the discussion after [22, Theorem 2.4]) that reflexive partitions can be characterized by association schemes, as detailed in the following remark.

\begin{remark}
By [48, Theorem 1], $\Gamma$ is a reflexive partition of $H$ if and only if $\{1_H\}\in\Gamma$, and for any $U,V\in\Gamma$ and $w,z\in H$ with $w\sim_{\Gamma}z$, it holds that $|\{(u,v)\in U\times V\mid uv=w\}|=|\{(u,v)\in U\times V\mid uv=z\}|$. As a corollary, reflexivity can be characterized within the ambient group.
\end{remark}

We collect some important properties of reflexive partitions in the following lemma.

\setlength{\parindent}{0em}
\begin{lemma}
{\bf{(1)}}\,\,$\{1_{G}\}\in\textbf{\textit{l}}(\Gamma)$, and for any $A\in\textbf{\textit{l}}(\Gamma)$, it holds that $\{a^{-1}\mid a\in A\}\in\textbf{\textit{l}}(\Gamma)$. Similarly, $\{1_{H}\}\in\textbf{\textit{r}}(\Lambda)$, and for any $B\in\textbf{\textit{r}}(\Lambda)$, it holds that $\{b^{-1}\mid b\in B\}\in\textbf{\textit{r}}(\Lambda)$.

{\bf{(2)}}\,\,$|\Gamma|\leqslant|\textbf{\textit{l}}(\Gamma)|$, and $\textbf{\textit{r}}(\textbf{\textit{l}}(\Gamma))$ is finer than $\Gamma$. Moreover, $\Gamma$ is reflexive if and only if $|\Gamma|=|\textbf{\textit{l}}(\Gamma)|$.

{\bf{(3)}}\,\,If $\Gamma$ is a reflexive partition of $H$, then $\textbf{\textit{l}}(\Gamma)$ is a reflexive partition of $G$.

{\bf{(4)}}\,\,Suppose that $\Gamma$ is a reflexive partition of $H$ and $\Lambda=\textbf{\textit{l}}(\Gamma)$, and let $\rho:\Lambda\times\Gamma\longrightarrow \mathbb{C}$ and $\varepsilon:\Lambda\times\Gamma\longrightarrow \mathbb{C}$ be the left and right generalized Krawtchouk matrices of $(\Lambda,\Gamma)$ with respect to $f$, respectively. Then, for any $(A,B)\in\Lambda\times\Gamma$, it holds that
\begin{equation}|A|\cdot\rho(A,B)=|B|\cdot\varepsilon(A,B).\end{equation}
For any $(U,V,W)\in\Gamma^{3}$ and $w\in W$, it holds that
\begin{equation}|G|\cdot|\{(u,v)\in U\times V\mid uv=w\}|=\sum_{A\in\Lambda}\overline{\varepsilon(A,W)}\rho(A,U)\rho(A,V).\end{equation}
\end{lemma}

\begin{proof}
Part (1) follows from [22, Remark 2.2], and (2), (3) follow from [22, Theorem 2.4]. So we only prove (4). For any $(A,B)\in\Lambda\times\Gamma$, we have
$$|A|\cdot\rho(A,B)=\sum_{a\in A}\sum_{b\in B}f(a,b)=\sum_{b\in B}\sum_{a\in A}f(a,b)=|B|\cdot\varepsilon(A,B),$$
establishing (2.7). Next, for any $(U,V,W)\in\Gamma^{3}$ and $w\in W$, By (1), (3) of Lemma 2.1, we have
\begin{eqnarray*}
\begin{split}
|G|\cdot|\{(u,v)\in U\times V\mid uv=w\}|&=\sum_{(u,v)\in U\times V}\sum_{a\in G}f(a,uvw^{-1})\\
&=\sum_{a\in G}\overline{f(a,w)}\left(\sum_{(u,v)\in U\times V}f(a,u)f(a,v)\right)\\
&=\sum_{A\in\Lambda}\left(\sum_{a\in A}\overline{f(a,w)}\right)\rho(A,U)\rho(A,V)\\
&=\sum_{A\in\Lambda}\overline{\varepsilon(A,W)}\rho(A,U)\rho(A,V),
\end{split}
\end{eqnarray*}
establishing (2.8), as desired.
\end{proof}

\subsection{Codes over finite Frobenius rings with respect to homogeneous weight}
\setlength{\parindent}{2em}
Throughout this subsection, let $R$ be a finite ring, which is always assumed to be associative with a multiplicative identity $1_R\neq0$, and let $U$ be the set of all the multiplicative invertible elements of $R$. It has been proven in [26, Theorem 1.3] that there exists a unique map $\omega:R\longrightarrow \mathbb{Q}$ satisfying the following three conditions:\vspace*{1mm}

$(i)$\,\,$\omega(0)=0$;

$(ii)$\,\,For any $x\in R$ and $u\in U$, it holds that $\omega(ux)=\omega(x)$;

$(iii)$\,\,For any $x\in R-\{0\}$, it holds that $\sum_{y\in Rx}\omega(y)=|Rx|$,\vspace*{1mm}\\
and $\omega$ is referred to as the \textit{normalized homogeneous weight} on $R$ (see [21, Section 3]).

A \textit{generating character} of $R$ is an additive character $\chi\in\Hom((R,+),\mathbb{C}^{\ast})$ such that the only left or right ideal of $R$ contained in $\ker(\chi)$ is $\{0\}$, and $R$ is referred to as a \textit{Frobenius ring} if $R$ has a generating character (see [44, Section 4]). An explicit formula for the normalized homogeneous weight on a finite Frobenius ring has been established in [27, Theorem 2] (also see [21, Equations (3.1) and (3.2)]). More precisely, if $\chi$ is a generating character of $R$, then for any $b\in R$,
\begin{equation}\omega(b)=1-\frac{1}{|U|}\sum_{u\in U}\chi(ub)=1-\frac{1}{|U|}\sum_{u\in U}\chi(bu).\end{equation}
From now on, suppose that $R$ is a Frobenius ring, and let $\Omega$ be a non-empty finite set. Any left (\textit{resp.}, right) $R$-submodule of $R^{\Omega}$ is referred to as a \textit{left (\textit{resp.}, right) $R$-linear code}. Homogeneous weight naturally extends to vectors in $R^{\Omega}$ (see, e.g., [10, Section 2.2]). More precisely, for any $\theta\in R^{\Omega}$, the  \textit{homogeneous weight} of $\theta$ is defined as
\begin{equation}\whom(\theta)\triangleq\sum_{i\in\Omega}\omega(\theta_i)\in\mathbb{Q}.\end{equation}
Following \cite{8,10,11,28}, an $R$-linear code $C$ is said to be a \textit{two-weight code} if $C$ has exactly two non-zero homogeneous weights.

We consider $R$-linear codes obtained from \textit{non-degenerate $R$-bilinear maps}. More precisely, let $X$ be a finite left $R$-module, $Y$ be a finite right $R$-module, and let $\langle~,~\rangle:X\times Y\longrightarrow R$ be an \textit{$R$-bilinear map}, i.e., $\langle a+b,c\rangle=\langle a,c\rangle+\langle b,c\rangle$, $\langle a,c+d\rangle=\langle a,c\rangle+\langle a,d\rangle$, $\langle ra,c\rangle=r\langle a,c\rangle$, $\langle a,cr\rangle=\langle a,c\rangle r$ for all $a,b\in X$, $c,d\in Y$ and $r\in R$. For any $P\subseteq X$ and $Q\subseteq Y$, let
\begin{equation}P^{\bot}=\{\beta\in Y\mid\forall~\alpha\in P:\langle\alpha,\beta\rangle=0\},~{^{\bot}Q}=\{\gamma\in X\mid \forall~\theta\in Q:\langle\gamma,\theta\rangle=0\}.\end{equation}
We further assume that $\langle~,~\rangle$ is \textit{non-degenerate}, i.e., $X^{\bot}=\{0\}$, ${^{\bot}Y}=\{0\}$. For any $(y_i\mid i\in\Omega)\in Y^{\Omega}$, we define the left $R$-linear code
$$C=\{(\langle\alpha,y_i\rangle\mid i\in\Omega)\mid\alpha\in X\},$$
i.e., a codeword of $C$ is an element $(\langle\alpha,y_i\rangle\mid i\in\Omega)\in R^{\Omega}$ for some $\alpha\in X$, and $(y_i\mid i\in\Omega)$ is referred to as a \textit{defining tuple} of the code $C$. Note that by [2, Theorem 30.1], we have $C=\{(f(y_i)\mid i\in\Omega)\mid f\in\Hom_{R}(Y,R)\}$, and hence $C$ only depends on $Y$ and the tuple $(y_i\mid i\in\Omega)$, and is independent of the choice of $\langle~,~\rangle$. However, it is often convenient to use appropriate bilinear maps. When the defining tuple does not have repeated entries, the code is actually determined by a subset of $Y$. For this special case, for any given $Q\subseteq Y$, we set
\begin{equation}\mathcal{C}_{(R,Y)}(Q)\triangleq\{(\langle\alpha,\beta\rangle\mid\beta\in Q)\mid \alpha\in X\}\subseteq R^{Q},\end{equation}
where $Q$ is referred to as a \textit{defining set}. Similarly, for any $P\subseteq X$, define the right $R$-linear code
\begin{equation}\mathcal{D}_{(R,X)}(P)\triangleq\{(\langle\gamma,\theta\rangle\mid\gamma\in P)\mid \theta\in Y\}\subseteq R^{P}.\end{equation}
We will always consider codes obtained from \textit{$U$-invariant} defining sets. More precisely, a subset $Q\subseteq Y$ (\textit{resp.}, $P\subseteq X$) is said to be $U$-invariant if $\beta c\in Q$ for all $c\in U$ and $\beta\in Q$ (\textit{resp.}, $c\alpha\in P$ for all $c\in U$ and $\alpha\in P$).

We end this subsection with the following example of Frobenius rings and non-degenerate bilinear maps that will be used in Sections 4 and 5.

\setlength{\parindent}{0em}
\begin{example}{\bf{(1)}}\,\,Let $\mathbb{F}$ be a finite field with $|\mathbb{F}|=q$. Then, any non-trivial additive character of $\mathbb{F}$ is a generating character. Moreover, the normalized homogeneous weight on $\mathbb{F}$ maps every non-zero element to $\frac{q}{q-1}$.

{\bf{(2)}}\,\,Up to isomorphism, there are exactly four finite rings of cardinality $4$, namely, $\mathbb{Z}_2\times\mathbb{Z}_2$, $\mathbb{Z}_{4}$, $\mathbb{Z}_2[x]/(x^{2})$ and the field $\mathbb{F}_4$, all of which are commutative and Frobenius (see [10, Lemma 21]).

{\bf{(3)}}\,\,When $X=Y=R^{\Omega}$, the standard inner product $\langle~,~\rangle:R^{\Omega}\times R^{\Omega}\longrightarrow R$ defined as $\langle\gamma,\theta\rangle=\sum_{i\in\Omega}\gamma_i\theta_i$ is a non-degenerate $R$-bilinear map.

{\bf{(4)}}\,\,Let $\mathbb{F}$ be a finite field, $\mathbb{E}$ be a finite field extension of $\mathbb{F}$, and let $g:\mathbb{E}\longrightarrow\mathbb{F}$ be a non-zero $\mathbb{F}$-linear map. Then, $(a,b)\mapsto g(ab)$ induces a non-degenerate $\mathbb{F}$-bilinear map defined on $\mathbb{E}\times\mathbb{E}$.
\end{example}

\setlength{\parindent}{2em}

\subsection{$r$-Minimal codes over finite fields}
\setlength{\parindent}{2em}
Let $\mathbb{F}$ be a finite field with $|\mathbb{F}|=q$, and let $\Omega$ be a nonempty finite set. For any $\theta\in\mathbb{F}^{\Omega}$, the \textit{Hamming support} and \textit{Hamming weight} of $\theta$ are respectively defined as $\supp(\theta)\triangleq\{i\in\Omega\mid\theta_i\neq0\}$ and $\wt(\theta)\triangleq|\supp(\theta)|$. As a corollary of (1) of Example 2.2, for any $\theta\in\mathbb{F}^{\Omega}$, we have \begin{equation}\whom(\theta)=\frac{q}{q-1}\wt(\theta).\end{equation}
Therefore the number of non-zero homogeneous weights of a linear code is equal to that of non-zero Hamming weights, and in particular, we will simply use the term ``two-weight code'' for $\mathbb{F}$-linear codes endowed with either homogeneous weight or Hamming weight.

For a linear code $C\leqslant_{\mathbb{F}}\mathbb{F}^{\Omega}$ and any $r\in\mathbb{N}$, $C$ is said to be \textit{$r$-minimal} if for any $r$-dimensional $\mathbb{F}$-subspaces $B,D\leqslant_{\mathbb{F}}C$ with $\bigcup_{\beta\in B}\supp(\beta)\subseteq\bigcup_{\theta\in D}\supp(\theta)$, it holds that $B=D$. We simply say that $C$ is \textit{minimal} provided that $C$ is $1$-minimal.

Minimal codes have been found very useful in secret sharing in 1990s (see \cite{34}): since the Hamming support of every non-zero codeword is minimal with respect to inclusion, the minimal access sets of the secret sharing scheme based on a minimal code can be determined (see [20, Theorem 12]), which largely facilities the use of the scheme. Minimal codes also have important applications in constructing decoding algorithms and secure two-party computation (see \cite{3,13}).

In the last decade, algebraic and combinatorial properties of minimal codes have been extensively explored (see \cite{1,5,14,42,46} and references therein). Among others, it has been proven in \cite{1,42} that a linear code is minimal if and only if the columns of its generator matrix form a cutting blocking set, providing an important combinatorial characterization of minimal codes. An $r$-minimal code is an extension of a minimal code, and has been proposed and studied recently in \cite{5,14,46,47}. It has been proven in \cite{14,46} that if a $k$-dimensional linear code $C$ is $r$-minimal for some $1\leqslant r\leqslant k-1$, then $C$ is $s$-minimal for all $0\leqslant s\leqslant r$, and in particular, $C$ is minimal. Hence $r$-minimality can be regarded as an enhancement of minimality.

A very useful criterion for minimality is the Ashikhmin-Barg condition (see [3, Lemma 2.1]). More precisely, let $\{0\}\neq C\leqslant_{\mathbb{F}}\mathbb{F}^{\Omega}$, and let $d$ and $w$ denote the minimal and maximal Hamming weights of all the non-zero codewords of $C$, respectively. We say that $C$ satisfies the \textit{Ashikhmin-Barg condition} if $\frac{d}{w}>1-\frac{1}{q}$, in which case $C$ is minimal. More generally, we have the following sufficient condition for $r$-minimality, which will be used frequently in Sections 4 and 5.

\setlength{\parindent}{0em}
\begin{lemma}(see [46, Theorem 3.3])
$C$ is $r$-minimal for any $r\in\mathbb{N}$ with $\frac{d}{w}>1-q^{-r}$.
\end{lemma}

\section{Two-weight subsets of finite abelian groups}

\setlength{\parindent}{0em}
\begin{definition}
Let $H$ be a finite abelian group. We say a subset $B\subseteq H$ is a two-weight subset of $H$ if $\emptyset\subsetneqq B\subsetneqq H-\{1_H\}$ and $\{\{1_H\},B,(H-\{1_H\})-B\}$ is a reflexive partition of $H$.
\end{definition}

\setlength{\parindent}{2em}
Note that with Remark 2.1, it can be verified that $B$ is a two-weight subset of $H$ if and only if $B$ is a partial difference set in $H$ (see [33, Section 1]). Furthermore, if $\{b^{-1}\mid b\in B\}=B$, then $B$ is a two-weight subset of $H$ if and only if the graph $E\subseteq H^{2}$ defined as $(y,z)\in E\Longleftrightarrow y^{-1}z\in B$ is a strongly regular graph (see [33, Proposition 1.1]). We propose Definition 3.1 in order to underpin our partition-based approach towards two-weight codes.

\subsection{Basic properties of two-weight subsets}
\setlength{\parindent}{2em}
In the rest of this section, let $G$ and $H$ be finite abelian groups with $|G|=|H|=q$, and let $f:G\times H\longrightarrow \mathbb{C}^{*}$ be a non-degenerate pairing. We will use notations $C^{\ddagger}$, ${^{\ddagger}D}$, $\textbf{\textit{l}}(\Gamma)$ and $\textbf{\textit{r}}(\Lambda)$ as in Section 2.1.

\setlength{\parindent}{0em}
\begin{proposition}
Let $B\subseteq H-\{1_H\}$, and let $I=\{\sum_{b\in B}f(a,b)\mid a\in G,a\neq1_G\}$. Then, $B$ is a two-weight subset of $H$ if and only if $|I|=2$. Moreover, suppose that $\emptyset\subsetneqq B\subsetneqq H-\{1_H\}$, and let $\Theta=\{\{1_H\},B,(H-\{1_H\})-B\}$. Then, for any $a,c\in G-\{1_G\}$, $a\sim_{\textbf{\textit{l}}(\Theta)}c$ if and only if $\sum_{b\in B}f(a,b)=\sum_{b\in B}f(c,b)$. Consequently, we have $|\textbf{\textit{l}}(\Theta)|-1=|I|\geqslant2$.
\end{proposition}

\begin{proof}
Note that if $B=H-\{1_H\}$, then (2.2) implies that $I\subseteq\{-1\}$. Hence in what follows, we assume that $\emptyset\subsetneqq B\subsetneqq H-\{1_H\}$. Then, the first assertion of the ``moreover'' part follows from (2.2), which, together with (1), (2) of Lemma 2.2, implies that $|I|=|\textbf{\textit{l}}(\Theta)|-1\geqslant2$; furthermore, $B$ is a two-weight subset of $H$ iff $\Theta$ is reflexive, iff $|\textbf{\textit{l}}(\Theta)|=|\Theta|=3$, iff $|I|=2$, as desired.
\end{proof}

\setlength{\parindent}{2em}
Now we show that the dual of the reflexive partition obtained from a two-weight subset gives rise to ``dual'' two-weight subsets. Counterpart results for strongly regular graphs have been established in [19, Section 2.6.3].

\begin{proposition}
Let $B$ be a two-weight subset of $H$, and let $\Theta=\{\{1_H\},B,(H-\{1_H\})-B\}$. Then, $(H-\{1_H\})-B$ is a two-weight subset of $H$, and $\{b^{-1}\mid b\in B\}\in\{B,(H-\{1_H\})-B\}$. Moreover, fix $A\in\textbf{\textit{l}}(\Theta)$ with $A\neq\{1_G\}$. Then, $\textbf{\textit{l}}(\Theta)$ is a reflexive partition of $G$ with $\textbf{\textit{l}}(\Theta)=\{\{1_G\},A,(G-\{1_G\})-A\}$, and both $A$ and $(G-\{1_G\})-A$ are two-weight subsets of $G$.
\end{proposition}

\begin{proof}
Since $\Theta$ is reflexive, $(H-\{1_H\})-B$ is a two-weight subset of $H$. By Lemma 2.2, we have $\{b^{-1}\mid b\in B\}\in\Theta$, $\{1_G\}\in\textbf{\textit{l}}(\Theta)$, $|\textbf{\textit{l}}(\Theta)|=|\Theta|=3$ and $\textbf{\textit{l}}(\Theta)$ is reflexive, which further establishes the desired result.
\end{proof}

\setlength{\parindent}{2em}
The following result will be used in Section 4.1 for characterizing homogeneous two-weight codes whose partitions of codewords induced by homogeneous weight are reflexive.

\setlength{\parindent}{0em}
\begin{proposition}
Let $\pi\in \mathbb{C}^{H}$, $A\subseteq G-\{1_G\}$, $u,v\in\mathbb{C}$. Suppose that for any $a\in G-\{1_G\}$,
\begin{equation}
\begin{split}
\sum_{b\in H}f(a,b)\pi(b)=\begin{cases}
u,&a\in A;\vspace*{2mm}\\
v,&a\not\in A.
\end{cases}
\end{split}
\end{equation}
Then, for any $d\in H$, it holds that
\begin{equation}
\begin{split}
q\pi(d)=\begin{cases}
\left(\sum_{b\in H}\pi(b)\right)+(u-v)\overline{\left(\sum_{a\in A}f(a,d)\right)}-v,&d\neq1_H;\vspace*{2mm}\\
\left(\sum_{b\in H}\pi(b)\right)+|A|(u-v)+(q-1)v,&d=1_H.
\end{cases}
\end{split}
\end{equation}
Furthermore, if $u\neq v$, then for any $d,h\in H-\{1_H\}$, $\sum_{a\in A}f(a,d)=\sum_{a\in A}f(a,h)$ if and only if $\pi(d)=\pi(h)$; consequently, $A$ is a two-weight subset of $G$ if and only if $|\{\pi(b)\mid b\in H,b\neq1_H\}|=2$.
\end{proposition}

\begin{proof}
Define $\varphi\in\mathbb{C}^{G}$ as $\varphi(a)=\sum_{b\in H}f(a,b)\pi(b)$, and let $d\in H$. Noticing that $f(a,b)\overline{f(a,d)}=f(a,bd^{-1})$ for all $b\in H$, by (3) of Lemma 2.1, we have
\begin{eqnarray*}
\begin{split}
\sum_{a\in G}\varphi(a)\overline{f(a,d)}&=\sum_{a\in G}\sum_{b\in H}f(a,b)\pi(b)\overline{f(a,d)}=\sum_{b\in H}\left(\sum_{a\in G}f(a,bd^{-1})\right)\pi(b)=q\pi(d).
\end{split}
\end{eqnarray*}
On the other hand, (3.1) implies that
\begin{eqnarray*}
\begin{split}
\sum_{a\in G}\varphi(a)\overline{f(a,d)}&=\varphi(1_G)+u\left(\sum_{a\in A}\overline{f(a,d)}\right)+v\left(\sum_{a\in (G-\{1_G\})-A}\overline{f(a,d)}\right)\\
&=\varphi(1_G)+(u-v)\left(\sum_{a\in A}\overline{f(a,d)}\right)+v\left(\sum_{a\in G-\{1_G\}}\overline{f(a,d)}\right),
\end{split}
\end{eqnarray*}
which, together with (3) of Lemma 2.1, further establishes (3.2). The rest follows from (3.2) and Proposition 3.1.
\end{proof}

\subsection{Krawtchouk coefficients of partitions induced by two-weight subsets}
\setlength{\parindent}{2em}
In this subsection, let $B$ be a two-weight subset of $H$, $\Gamma=\{\{1_H\},B,(H-\{1_H\})-B\}$, $\Lambda=\textbf{\textit{l}}(\Gamma)$, and fix $A\in\Lambda$ with $A\neq\{1_G\}$. Moreover, let $\rho:\Lambda\times\Gamma\longrightarrow \mathbb{C}$ and $\varepsilon:\Lambda\times\Gamma\longrightarrow \mathbb{C}$ be the left and right generalized Krawtchouk matrices of $(\Lambda,\Gamma)$ with respect to $f$, respectively, and set $u\triangleq\rho(A,B)$, $v\triangleq\rho((G-\{1_G\})-A,B)$, $x\triangleq\varepsilon(A,B)$, $y\triangleq\varepsilon(A,(H-\{1_H\})-B)$. Then, by (2.2), we have $\rho(A,(H-\{1_H\})-B)=-u-1$, $\rho((G-\{1_G\})-A,(H-\{1_H\})-B)=-v-1$, and similarly, $\varepsilon((G-\{1_G\})-A,B)=-x-1$, $\varepsilon((G-\{1_G\})-A,(H-\{1_H\})-B)=-y-1$.

Now we use Equations (2.7) and (2.8) in (4) of Lemma 2.2 to derive various relations among $u,v,x,y$, as detailed in the following two results.

\setlength{\parindent}{0em}
\begin{proposition}
{\bf{(1)}}\,\,$|A|u=|B|x$, $-|A|(u+1)=(q-1-|B|)y$.

{\bf{(2)}}\,\,$(q-1-|A|)v=-|B|(x+1)=-|A|u-|B|$, $(q-1-|A|)(v+1)=(q-1-|B|)(y+1)$.

{\bf{(3)}}\,\,$|A|(v-u)=(q-1)v+|B|$.
\end{proposition}

\begin{proof}
Parts (1) and (2) follow from (2.7), and (3) follows from the first part of (2), as desired.
\end{proof}

\setlength{\parindent}{0em}
\begin{theorem}
{\bf{(1)}}\,\,If $\{b^{-1}\mid b\in B\}=(H-\{1_H\})-B$, then we have $q\equiv3~(\bmod~4)$, $\{a^{-1}\mid a\in A\}=(G-\{1_G\})-A$, $x=u=\frac{-1\pm\sqrt{-q}}{2}$, $y=v=\overline{u}$, and $|B\cap\theta B|=\frac{q-3}{4}$ for all $\theta\in H-\{1_H\}$.

{\bf{(2)}}\,\,If $B=\{b^{-1}\mid b\in B\}$, then $u,v,x,y$ are real numbers satisfying $x(u-v)=q-|B|+v$, $y(u-v)=v-|B|$, $(x-y)(u-v)=q$;

{\bf{(3)}}\,\,If $B=\{b^{-1}\mid b\in B\}$, then $|B|+uv=q^{-1}(|B|-u)(|B|-v)$, and for any $\theta\in H-\{1_H\}$,
\begin{equation}
\begin{split}
|B\cap\theta B|=\begin{cases}
|B|+uv+u+v,&\theta\in B;\\
|B|+uv,&\theta\not\in B;
\end{cases}
\end{split}
\end{equation}
moreover, we have $uv,u+v\in\mathbb{Z}$, $|B|-q\leqslant\min(u,v)\leqslant-1$, $0\leqslant\max(u,v)\leqslant|B|$.
\end{theorem}

\begin{proof}
{\bf{(1)}}\,\,By (2) of Lemma 2.1, we have $\{a^{-1}\mid a\in A\}\in\Lambda$. For any $b\in B$, since $b\not\sim_{\Gamma}b^{-1}$ and $\Gamma=\textbf{\textit{r}}(\Lambda)$, we have $\sum_{a\in A}f(a,b)\neq\sum_{a\in A}f(a,b^{-1})=\sum_{a\in A}f(a^{-1},b)$, which implies that $A\neq\{a^{-1}\mid a\in A\}$. It follows that $\{a^{-1}\mid a\in A\}=(G-\{1_G\})-A$, as desired. Next, by (1), (2) of Proposition 3.4, we have $x=u$, $y=v$ and $u+v=-1$; moreover, (1) of Lemma 2.1 implies that $v=\overline{u}=\overline{x}$, as desired. Now an application of (3.2) in Proposition 3.3 to any $d\in B$ implies that $q=|B|+(u-v)\overline{x}-v=|B|+2u(-u-1)$, which implies that $u^{2}+u+\frac{q+1}{4}=0$, and hence $u=\frac{-1\pm\sqrt{-q}}{2}$, as desired. Finally, let $\theta\in H-\{1_H\}$. Suppose that $\theta\in W$, where $\{1_H\}\neq W\in\Gamma$. An application of (2.8) to $U=B$, $V=(H-\{1_H\})-B$ and $W$ implies that
\begin{eqnarray*}
\begin{split}
q|B\cap\theta B|&=\left(\frac{q-1}{2}\right)^{2}+\overline{\varepsilon(A,W)}u(-u-1)+\overline{\varepsilon((G-\{1_G\})-A,W)}v(-v-1)\\
&=\frac{(q-1)^{2}}{4}+(-1)u(-u-1)=\frac{(q-1)^{2}}{4}-\frac{q+1}{4}=\frac{q^{2}-3q}{4},
\end{split}
\end{eqnarray*}
which implies that $|B\cap\theta B|=\frac{q-3}{4}$ and $q\equiv3~(\bmod~4)$, as desired.

{\bf{(2)}}\,\,By (1) of Lemma 2.1, we have $u=\overline{u}$, which, together with Proposition 3.4, further implies that $u,v,x,y\in\mathbb{R}$, as desired. Next, an application of (3.2) to any $d\in B$ implies that $q=|B|+(u-v)x-v$, which further implies that $x(u-v)=q-|B|+v$; similarly, an application of (3.2) to any $d\in(H-\{1_H\})-B$ implies that $0=|B|+(u-v)y-v$, which further implies that $y(u-v)=v-|B|$ and $(x-y)(u-v)=q$, as desired.

{\bf{(3)}}\,\,By Proposition 3.4 and (2), we have
$$q-|B|+v=x(u-v)=\frac{|A|u}{|B|}(u-v)=\frac{-((q-1)v+|B|)u}{|B|}=\frac{-(q-1)uv-|B|u}{|B|},$$
which implies that $|B|q+quv=|B|^{2}-|B|u-|B|v+uv=(|B|-u)(|B|-v)$, as desired. Now let $\theta\in H-\{1_H\}$. If $\theta\in B$, then an application of (2.8) to $U=V=W=B$ implies that
\begin{eqnarray*}
\begin{split}
q|B\cap \theta B|&=|B|^{2}+xu^{2}+(-x-1)v^{2}\\
&=|B|^{2}+x(u-v)(u+v)-v^{2}\\
&=|B|^{2}+(q-|B|+v)(u+v)-v^{2}\\
&=(|B|-u)(|B|-v)+q(u+v)\\
&=|B|q+quv+q(u+v),
\end{split}
\end{eqnarray*}
as desired. Similarly, if $\theta\not\in B$, then with $y(u-v)=v-|B|$, an application of (2.8) to $U=V=B$ and $W=(H-\{1_H\})-B$ implies that $q|B\cap \theta B|=q|B|+quv$, which further establishes (3.3). By (3.3), $uv$ and $uv+u+v$ are non-positive integers, which implies that $u+v\in\mathbb{Z}$ and $\max(u,v)\geqslant0$. By (2) of Lemma 2.1, we have $\max(u,v)\leqslant|B|$ and $\max(-u-1,-v-1)\leqslant q-1-|B|$, which implies that $|B|-q\leqslant\min(u,v)$, as desired. Finally, let $\theta\in B$. Then, we have $B\cap \theta B\subseteq \theta B-\{1_H\}$, which, together with (3.3), implies that $|B|+uv+u+v\leqslant|\theta B-\{1_H\}|=|B|-1$. It follows that $0\geqslant uv+u+v+1=(u+1)(v+1)$ and hence $\min(u,v)\leqslant-1$, as desired.
\end{proof}

\setlength{\parindent}{2em}
We remark that Theorem 3.1 has essentially been established in the literature in terms of partial difference sets (see, e.g., [36, Lemma 2.14] and [33, Section 3]), and we restate and reprove it in terms of reflexive partitions.

Next, we show that the last two inequalities of (3) of Theorem 3.1 become equalities if and only if $\Gamma$ coincides with the partition in (3) of Example 2.1, i.e., $\Gamma$ is induced by a subgroup of $H$.

\setlength{\parindent}{0em}
\begin{corollary}
{\bf{(1)}}\,\,$\langle B\rangle\subsetneqq H$ if and only if $\{-1,|B|\}\cap\{u,v\}\neq\emptyset$, if and only if $\{u,v\}=\{-1,|B|\}$, if and only if $B\cup\{1_H\}\leqslant H$.

{\bf{(2)}}\,\,$\langle H-B\rangle\subsetneqq H$ if and only if $\{|B|-q,0\}\cap\{u,v\}\neq\emptyset$, if and only if $\{u,v\}=\{|B|-q,0\}$, if and only if $H-B\leqslant H$.
\end{corollary}

\begin{proof}
We only prove (1) and the proof of (2) is similar. First, if $\langle B\rangle\subsetneqq H$, then we can choose $c\in {^{\ddagger}B}-\{1_G\}$, and it follows that $|B|=\sum_{b\in B}f(c,b)\in\{u,v\}$, as desired. Second, suppose that $\{-1,|B|\}\cap\{u,v\}\neq\emptyset$. By (3) of Theorem 3.1, we have $q(|B|+uv)=(|B|-u)(|B|-v)$, which implies that $u=|B|\Longleftrightarrow v=-1$ and $v=|B|\Longleftrightarrow u=-1$, which further implies that $\{u,v\}=\{-1,|B|\}$, as desired. Third, suppose that $\{u,v\}=\{-1,|B|\}$. Let $\theta\in B$. By (3) of Theorem 3.1, we have $|B\cap\theta B|=|B|-1=|\theta B-\{1_H\}|$, which, together with $B\cap\theta B\subseteq \theta B-\{1_H\}$, implies that $B\cap\theta B=\theta B-\{1_H\}$ and hence $\theta B\subseteq B\cup \{1_H\}$. It follows that $B\cup \{1_H\}$ is closed under multiplication, which implies that $B\cup\{1_H\}\leqslant H$, as desired. Finally, if $B\cup\{1_H\}\leqslant H$, then $\langle B\rangle=B\cup\{1_H\}\subsetneqq H$, completing the proof.
\end{proof}

\setlength{\parindent}{2em}
Finally, we consider the special case $|A|=|B|$. The following corollary will be used in Sections 4 and 5 to obtain two-weight codes.

\setlength{\parindent}{0em}
\begin{corollary}
Assume that $B=\{b^{-1}\mid b\in B\}$ and $|A|=|B|$, and let $c\triangleq\sqrt{q}$. Then, we have $(v-u)^{2}=q$, and there exists $\pi\in\{1,-1\}$ such that $x=u=\frac{|B|}{\pi c+1}-\pi c$, $y=v=\frac{|B|}{\pi c+1}$. Moreover, if $q$ is a square number, then we have $u,v\in\mathbb{Z}$ and $(c+\pi)\mid|B|$.
\end{corollary}

\begin{proof}
First, by (1), (2) of Proposition 3.4, we have $x=u$, $y=v$. Next, by (2) of Theorem 3.1, we have $(v-u)^{2}=q$, and hence $v-u=\pi c$ for some $\pi\in\{1,-1\}$; moreover, by (2) of Proposition 3.4, we have $|B|u+(q-1-|B|)v=-|B|$. These two equations implies that $v=\frac{|B|}{\pi c+1}$ and $u=\frac{|B|}{\pi c+1}-\pi c$, as desired. Finally, if $q$ is a square number, then $v+u$, $v-u$, $uv$ and $c$ are all integers, which implies that $u,v\in\mathbb{Z}$ and $(\pi c+1)\mid|B|$, as desired.
\end{proof}

\setlength{\parindent}{2em}
We illustrate Corollary 3.2 with the following example.

\begin{example}(see [12, Example SU2], [33, Theorem 2.2]) Suppose that $q$ is a square number, $s\in\{1,\dots,\sqrt{q}\}$, and let $(Q_1,\dots,Q_s)$ be a tuple of subgroups of $H$ of order $\sqrt{q}$ such that $|Q_i\cap Q_j|=1$ for all $i\neq j\in\{1,\dots,s\}$. Set $B=\bigcup_{i=1}^{s}Q_i-\{1_H\}$, $A=\bigcup_{i=1}^{s}{^{\ddagger}Q_i}-\{1_G\}$. Then, we have $\Lambda=\textbf{\textit{l}}(\Gamma)=\{\{1_G\},A,(G-\{1_G\})-A\}$, $|A|=|B|=s(\sqrt{q}-1)$, $x=u=\sqrt{q}-s$ and $y=v=-s$.
\end{example}

\section{Homogeneous two-weight linear codes over Frobenius rings and minimal two-weight Hamming metric codes over fields}
\setlength{\parindent}{2em}
In this section, we first study homogeneous two-weight codes over finite Frobenius rings in Sections 4.1 and 4.2, and then study two-weight Hamming metric codes over finite fields in Sections 4.3 and 4.4 with the help of results established in Section 4.2. More precisely, in Section 4.1, we classify all two-weight codes whose partitions of codewords induced by homogeneous weight are reflexive; in Section 4.2, we derive various relations between parameters of a two-weight code and those of its dual two-weight code; in Section 4.3, we derive a divisible relation on the product of the two non-zero weights, establish equivalence relations between bounds of non-zero weights of a two-weight code and minimality of its dual two-weight code, and derive weight distributions and $r$-minimality of a class of two-weight codes; finally, in Section 4.4, we show that except for a few special cases, for a two-weight code obtained from an invariant defining set $D$, either $D$ or its complement yields a minimal two-weight code which satisfies the Ashikhmin-Barg condition.

\subsection{Characterization of homogeneous two-weight codes}
\setlength{\parindent}{2em}
In this and the next subsection, let $R$ be a finite Frobenius ring, $U$ be the set of all the multiplicative invertible elements of $R$, $X$ be a finite left $R$-module, $Y$ be a finite right $R$-module, and let $\langle~,~\rangle:X\times Y\longrightarrow R$ be a non-degenerate $R$-bilinear map. For any $B\subseteq Y$ and $\alpha\in X$, set $$p(\alpha,B)\triangleq\whom(\langle\alpha,\beta\rangle\mid\beta\in B).$$
In addition, fix a generating character $\chi$ of $R$. Observe that $\chi\circ\langle~,~\rangle:X\times Y\longrightarrow\mathbb{C}^{\ast}$ is a non-degenerate pairing, for any $B\subseteq Y$, set ${^{\ddagger}B}\triangleq\{\alpha\in X\mid \forall~\beta\in B:\chi(\langle\alpha,\beta\rangle)=1\}$.

\setlength{\parindent}{0em}
\begin{lemma}
{\bf{(1)}}\,\,Let $\Omega$ be a non-empty finite set with $|\Omega|=n$, $(y_i\mid i\in\Omega)\in Y^{\Omega}$, $B=\bigcup_{i\in\Omega}y_iU$. For any $\beta\in Y$, set
$$c(\beta)=\frac{|\{i\in\Omega\mid y_i\in\beta U\}|}{|\beta U|}.$$
Then, for any $\alpha\in X$, we have
\begin{equation}\whom(\langle\alpha,y_i\rangle\mid i\in\Omega)=n-\sum_{\beta\in B}c(\beta)\chi(\langle\alpha,\beta\rangle)\geqslant0,\end{equation}
where $\whom(\langle\alpha,y_i\rangle\mid i\in\Omega)=0$ if and only if $\alpha\in{^{\ddagger}B}$. Moreover, for any $\xi,\gamma\in X$ with $\whom(\langle\gamma,y_i\rangle\mid i\in\Omega)=0$, it holds that $\whom(\langle\xi+\gamma,y_i\rangle\mid i\in\Omega)=\whom(\langle\xi,y_i\rangle\mid i\in\Omega)$.

{\bf{(2)}}\,\,Let $B\subseteq Y$ be $U$-invariant. Then, for any $\alpha\in X$, we have
\begin{equation}p(\alpha,B)=|B|-\sum_{\beta\in B}\chi(\langle\alpha,\beta\rangle)\in\mathbb{N},\end{equation}
where $p(\alpha,B)=0$ if and only if $\alpha\in{^{\ddagger}B}$.
\end{lemma}

\begin{proof}
{\bf{(1)}}\,\,Note that for any $\beta,\theta\in Y$ with $\theta\in \beta U$, it holds that $\theta U=\beta U$ and $c(\beta)=c(\theta)$. Let $I\subseteq\Omega$ such that for any $i\in\Omega$, there uniquely exists $j\in I$ with $y_i\in y_jU$. For any $\alpha\in X$, by (2.9) and (2.10), we have
\begin{eqnarray*}
\begin{split}
\whom(\langle\alpha,y_i\rangle\mid i\in\Omega)&=\sum_{i\in \Omega}\left(1-\frac{1}{|U|}\sum_{u\in U}\chi(\langle\alpha,y_i\rangle u)\right)\\
&=n-\sum_{i\in \Omega}\frac{1}{|U|}\left(\sum_{u\in U}\chi(\langle\alpha,y_iu\rangle)\right)\\
&=n-\sum_{i\in \Omega}\frac{1}{|y_i U|}\left(\sum_{\beta\in y_iU}\chi(\langle\alpha,\beta\rangle)\right)\\
&=n-\sum_{j\in I}\sum_{(i\in \Omega,y_i\in y_jU)}\frac{1}{|y_j U|}\left(\sum_{\beta\in y_jU}\chi(\langle\alpha,\beta\rangle)\right)\\
&=n-\sum_{j\in I}c(y_j)\left(\sum_{\beta\in y_jU}\chi(\langle\alpha,\beta\rangle)\right)\\
&=n-\sum_{j\in I}\left(\sum_{\beta\in y_jU}c(\beta)\chi(\langle\alpha,\beta\rangle)\right)\\
&=n-\sum_{\beta\in B}c(\beta)\chi(\langle\alpha,\beta\rangle),
\end{split}
\end{eqnarray*}
establishing the first equality of (4.1). Noticing that $\sum_{\beta\in B}c(\beta)=n$ and $c(\beta)\in\mathbb{Q}^{+}$ for all $\beta\in B$, by (2) of Lemma 2.1, we have $\whom(\langle\alpha,y_i\rangle\mid i\in\Omega)\geqslant0$, with equality holding iff $\alpha\in{^{\ddagger}B}$, as desired. Now we prove the ``moreover'' part. By $\whom(\langle\gamma,y_i\rangle\mid i\in\Omega)=0$, we have $\gamma\in{^{\ddagger}B}$. Hence for any $\beta\in B$, we have $\chi(\langle\xi+\gamma,\beta\rangle)=\chi(\langle\xi,\beta\rangle)$, which, together with (4.1), implies the desired result.

{\bf{(2)}}\,\,The first equality of (4.2) follows from (4.1). Moreover, note that $\chi(\langle\alpha,\beta\rangle)^{|R|}=1$ for all $\beta\in Y$, $p(\alpha,B)$ is both a rational number and an algebraic integer, and hence is an integer. Therefore the rest immediately follows from (1).
\end{proof}

\setlength{\parindent}{2em}
Now we characterize codes obtained from $U$-invariant defining sets from a partition perspective. The following theorem follows from Proposition 3.1 and (2) of Lemma 4.1 and is the first main result of this subsection.

\setlength{\parindent}{0em}
\begin{theorem}
Let $Q\leqslant(Y,+)$, $K={^{\ddagger}Q}$, and let $g:(X/K)\times Q\longrightarrow\mathbb{C}^{\ast}$ denote the non-degenerate pairing defined as $g(\gamma+K,\beta)=\chi(\langle\gamma,\beta\rangle)$ for all $\gamma\in X$, $\beta\in Q$. Let $B$ be a $U$-invariant subset of $Y$ with $\emptyset\subsetneqq B\subsetneqq Q-\{0\}$, $\Theta=\{\{0\},B,(Q-\{0\})-B\}$, and let $\Delta$ be the left dual partition of $\Theta$ with respect to $g$. Then, for any $\alpha,\gamma\in X-K$, $(\alpha+K)\sim_{\Delta}(\gamma+K)$ if and only if $p(\alpha,B)=p(\gamma,B)$. Consequently, we have
\begin{equation}|\Delta|-1=|\{p(\alpha,B)\mid \alpha\in X-K\}|\geqslant2.\end{equation}
Moreover, $|\{p(\alpha,B)\mid \alpha\in X-K\}|=2$ if and only if $B$ is a two-weight subset of $(Q,+)$, if and only if $\Theta$ is a reflexive partition of $(Q,+)$.
\end{theorem}

\setlength{\parindent}{2em}
Theorem 4.1 implies an equivalence relation between two-weight codes and two-weight subsets. With Proposition 4.1 which we establish later, part (1) of the following corollary slightly generalizes [28, Theorem 17] which has been established for proper codes, and part (2) recovers [28, Theorem 12] which has been established in terms of strongly regular graphs.

\setlength{\parindent}{0em}
\begin{corollary}
Let $B\subseteq Y-\{0\}$ be $U$-invariant, $Q$ be the subgroup of $(Y,+)$ generated by $B$, $K=\{\alpha\in X\mid p(\alpha,B)=0\}$, and let $g:(X/K)\times Q\longrightarrow\mathbb{C}^{\ast}$ be defined as $g(\gamma+K,\beta)=\chi(\langle\gamma,\beta\rangle)$ for all $\gamma\in X$, $\beta\in Q$. Then, the following two statements hold true:

{\bf{(1)}}\,\,$\mathcal{C}_{(R,Y)}(B)$ is a two-weight code if and only if $B$ is a two-weight subset of $(Q,+)$;

{\bf{(2)}}\,\,Suppose that $\mathcal{C}_{(R,Y)}(B)$ is a two-weight code. Let $w_1,w_2\in\mathbb{Z}^{+}$ denote the two distinct non-zero homogeneous weights of $\mathcal{C}_{(R,Y)}(B)$, $L=\{\alpha\in X\mid p(\alpha,B)=w_1\}$, $M=\{\alpha\in X\mid p(\alpha,B)=w_2\}$. Then, $\{\{K\},L/K,M/K\}$ is equal to the left dual partition of $\{\{0\},B,(Q-\{0\})-B\}$ with respect to $g$, and $L/K$ and $M/K$ are two-weight subsets of $(X/K,+)$. Moreover, $Q-B$ generates a proper subgroup of $(Q,+)$ if and only if $Q-B\leqslant(Y,+)$, if and only if $\{|B|,|Q|\}\cap\{w_1,w_2\}\neq\emptyset$, if and only if $\{w_1,w_2\}=\{|B|,|Q|\}$.
\end{corollary}

\begin{proof}
{\bf{(1)}}\,\,By Lemma 4.1, we have $K={^{\ddagger}Q}$; moreover, if $B=Q-\{0\}$, then $p(\alpha,B)=|Q|$ for all $\alpha\in X-K$. Hence we can assume $\emptyset\subsetneqq B\subsetneqq Q-\{0\}$, and the desired result follows from Theorem 4.1.

{\bf{(2)}}\,\,By (1), $B$ is a two-weight subset of $(Q,+)$. Hence the first two assertions follow from Theorem 4.1 and Proposition 3.2, and the ``moreover'' part follows from (4.2) and (2) of Corollary 3.1.
\end{proof}

\setlength{\parindent}{2em}
Now we turn to general two-weight codes obtained from a defining tuple of $Y$. Throughout the rest of this subsection, let $\Omega$ be a non-empty finite set with $|\Omega|=n$, $(y_i\mid i\in\Omega)\in (Y-\{0\})^{\Omega}$, $C=\{(\langle\alpha,y_i\rangle\mid i\in\Omega)\mid \alpha\in X\}$, $B=\bigcup_{i\in\Omega}y_iU$, and for any $\beta\in Y$, set
$$c(\beta)=\frac{|\{i\in\Omega\mid y_i\in\beta U\}|}{|\beta U|}.$$
Suppose that $C$ is a two-weight code, and let $w_1,w_2\in\mathbb{Q}^{+}$ with $w_1\neq w_2$ denote the two non-zero homogeneous weights of $C$. Set $K\triangleq\{\alpha\in X\mid\whom(\langle\alpha,y_i\rangle\mid i\in\Omega)=0\}={^{\ddagger}B}$, and set
$$L\triangleq\{\alpha\in X\mid\whom(\langle\alpha,y_i\rangle\mid i\in\Omega)=w_1\},~M\triangleq\{\alpha\in X\mid\whom(\langle\alpha,y_i\rangle\mid i\in\Omega)=w_2\}.$$
By (1) of Lemma 4.1, $(L/K)\cap(M/K)=\emptyset$, and hence $\{\{K\},L/K,M/K\}$ is a partition of $X/K$. Now we give an explicit necessary and sufficient condition for this partition to be reflexive. The following theorem is the second main result of this subsection.

\setlength{\parindent}{0em}
\begin{theorem}
$\{\{K\},L/K,M/K\}$ is a reflexive partition of $(X/K,+)$ if and only if $L/K$ is a two-weight subset of $(X/K,+)$, if and only if one of the following two conditions holds:

{\bf{(1)}}\,\,$B\cup\{0\}\leqslant(Y,+)$ and $|\{c(\beta)\mid \beta\in B\}|=2$;

{\bf{(2)}}\,\,$B\cup\{0\}$ is not a subgroup of $(Y,+)$, and $c(\beta)=c(\theta)$ for all $\beta,\theta\in B$.
\end{theorem}

\begin{proof}
The first equivalence follows from the definition. Next, let $Q$ be the subgroup of $(Y,+)$ generated by $B$, $I\triangleq\{c(\beta)\mid \beta\in Q-\{0\}\}$, and define $g:(X/K)\times Q\longrightarrow\mathbb{C}^{\ast}$ as $g(\gamma+K,\beta)=\chi(\langle\gamma,\beta\rangle)$. Note that $c(\beta)\neq0$ iff $\beta\in B$. By (1) of Lemma 4.1, for any $\alpha\in X-K$, we have
$$\sum_{\beta\in Q}c(\beta)g(\alpha+K,\beta)=\sum_{\beta\in B}c(\beta)\chi(\langle\alpha,\beta\rangle)=n-\whom(\langle\alpha,y_i\rangle\mid i\in\Omega)=\begin{cases}
n-w_1,&\alpha\in L;\vspace*{2mm}\\
n-w_2,&\alpha\in M.
\end{cases}$$
By Proposition 3.3, $L/K$ is a two-weight subset of $(X/K,+)$ iff $|I|=2$. Now if $B\cup\{0\}\leqslant(Y,+)$, then $B=Q-\{0\}$, which implies that $I=\{c(\beta)\mid \beta\in B\}$, establishing (1); if $B\cup\{0\}$ is not a subgroup of $(Y,+)$, then $B\subsetneqq Q-\{0\}$, and hence $I=\{c(\beta)\mid \beta\in B\}\cup\{0\}$, which implies that $|I|=2$ iff $c(\beta)=c(\theta)$ for all $\beta,\theta\in B$, establishing (2), as desired.
\end{proof}

\setlength{\parindent}{2em}
We illustrate the application of Theorem 4.2 with the following example of \cite{11}.

\begin{example}
Set $R=X=Y=\mathbb{Z}_6$ and $(y_i)=(2,3,2,2,2,3,3)$. Then, $C$ is a two-weight code with $\{w_1,w_2\}=\{6,12\}$, $B=\{2,3,4\}$, $K=\{0\}$, $c(2)=c(4)=2$, $c(3)=3$, and $B\cup\{0\}$ is not a subgroup of $(Y,+)$. Hence by Theorem 4.2, neither $L$ nor $M$ is a two-weight subset of $(X,+)$.
\end{example}

\setlength{\parindent}{2em}
Now we explore Conditions (1) and (2) of Theorem 4.2 in detail. More precisely, we show that in each case, we can find a two-weight code $H$ obtained from a $U$-invariant subset such that there exists a left $R$-module isomorphism between $C$ and $H$ that preserves their weight distributions. The case for Condition (2) is simple and directly follows from Lemma 4.1, as detailed in the following proposition.

\setlength{\parindent}{0em}
\begin{proposition}
Suppose that $\xi\in\mathbb{Q}^{+}$ and $c(\beta)=\xi$ for all $\beta\in B$. Then, we have $\xi=\frac{n}{|B|}$ and $\mathcal{C}_{(R,Y)}(B)$ is a two-weight code. More precisely, for any $\alpha\in X$, we have $(\langle\alpha,y_i\rangle\mid i\in\Omega)=0$ if and only if $(\langle\alpha,\beta\rangle\mid \beta\in B)=0$, and it holds that $p(\alpha,B)=\xi^{-1}\cdot \whom(\langle\alpha,y_i\rangle\mid i\in\Omega)$.
\end{proposition}

\setlength{\parindent}{2em}
The counterpart result for Condition (1) is presented in the following proposition.

\setlength{\parindent}{0em}
\begin{proposition}
Suppose that $Q\triangleq B\cup\{0\}\leqslant(Y,+)$ and $\{c(\beta)\mid \beta\in B\}=\{\lambda,\xi\}$, where $\lambda,\xi\in\mathbb{Q}^{+}$, $\lambda\neq\xi$. Let $D=\{\beta\in B\mid c(\beta)=\lambda\}$, $E=\{\beta\in B\mid c(\beta)=\xi\}$. Then, the following three statements hold true:

{\bf{(1)}}\,\,$D$ is a $U$-invariant two-weight subset of $(Q,+)$. More precisely, for any $\alpha\in X$,
\begin{equation}
\begin{split}
p(\alpha,D)=\begin{cases}
0,&\alpha\in K,\vspace*{2mm}\\
\frac{\xi|Q|-w_1}{\xi-\lambda},&\alpha\in L,\vspace*{2mm}\\
\frac{\xi|Q|-w_2}{\xi-\lambda},&\alpha\in M.
\end{cases}
\end{split}
\end{equation}
Moreover, $\mathcal{C}_{(R,Y)}(D)$ is a two-weight code if and only if $\xi|Q|\not\in\{w_1,w_2\}$, if and only if $D$ generates $Q$ in $(Y,+)$;

{\bf{(2)}}\,\,$E$ is a $U$-invariant two-weight subset of $(Q,+)$. More precisely, for any $\alpha\in X$,
\begin{equation}
\begin{split}
p(\alpha,E)=\begin{cases}
0,&\alpha\in K,\vspace*{2mm}\\
\frac{\lambda|Q|-w_1}{\lambda-\xi},&\alpha\in L,\vspace*{2mm}\\
\frac{\lambda|Q|-w_2}{\lambda-\xi},&\alpha\in M.
\end{cases}
\end{split}
\end{equation}
Moreover, $\mathcal{C}_{(R,Y)}(E)$ is a two-weight code if and only if $\lambda|Q|\not\in\{w_1,w_2\}$, if and only if $E$ generates $Q$ in $(Y,+)$;

{\bf{(3)}}\,\,At least one of $\mathcal{C}_{(R,Y)}(D)$ and $\mathcal{C}_{(R,Y)}(E)$ is a two-weight code. Moreover, suppose that $W\in\{D,E\}$ and $\mathcal{C}_{(R,Y)}(W)$ is a two-weight code, then for any $\alpha,\gamma\in X$, it holds that
\begin{equation}
(\langle\alpha,\beta\rangle\mid \beta\in W)=(\langle\gamma,\beta\rangle\mid \beta\in W)\Longleftrightarrow(\langle\alpha,y_i\rangle\mid i\in \Omega)=(\langle\gamma,y_i\rangle\mid i\in \Omega),
\end{equation}
\begin{equation}
p(\alpha,W)=p(\gamma,W)\Longleftrightarrow\whom(\langle\alpha,y_i\rangle\mid i\in \Omega)=\whom(\langle\gamma,y_i\rangle\mid i\in \Omega).
\end{equation}
\end{proposition}

\begin{proof}
Note that $K={^{\ddagger}Q}$, $B=Q-\{0\}$, and $D$ and $E$ are $U$-invariant. First, let $\alpha\in X-K$, and set $x\triangleq p(\alpha,D)$, $y\triangleq p(\alpha,E)$. By Lemma 4.1, we have the following two equations:
$$x+y=|D|-\left(\sum_{\beta\in D}\chi(\langle\alpha,\beta\rangle)\right)+|E|-\left(\sum_{\beta\in E}\chi(\langle\alpha,\beta\rangle)\right)=|B|-\sum_{\beta\in B}\chi(\langle\alpha,\beta\rangle)=|Q|,$$
$$
\whom(\langle\alpha,y_i\rangle\mid i\in \Omega)=\lambda|D|+\xi|E|-\lambda\left(\sum_{\beta\in D}\chi(\langle\alpha,\beta\rangle)\right)-\xi\left(\sum_{\beta\in E}\chi(\langle\alpha,\beta\rangle)\right)=\lambda x+\xi y,$$
which further establish (4.4) and (4.5), as desired. It then follows from (4.4), (4.5) and Theorem 4.1 that $D$ and $E$ are $U$-invariant two-weight subsets of $(Q,+)$, as desired. Now we prove the ``moreover'' part of (1). First, by (4.4), $\mathcal{C}_{(R,Y)}(D)$ is a two-weight code iff $0\not\in\{\frac{\xi|Q|-w_1}{\xi-\lambda},\frac{\xi|Q|-w_2}{\xi-\lambda}\}$, iff $\xi|Q|\not\in\{w_1,w_2\}$, as desired. Second, by Lemma 4.1, we have $\{\alpha\in X\mid p(\alpha,D)=0\}={^{\ddagger}D}$. Hence by (4.4), $\xi|Q|\not\in\{w_1,w_2\}$ iff ${^{\ddagger}D}=K={^{\ddagger}Q}$, iff $Q$ equals the subgroup of $(Y,+)$ generated by $D$, as desired. The proof of the ``moreover'' part of (2) is similar. Finally, we prove (3). Since $D\cup E=Q-\{0\}$, either $D$ or $E$ generates $Q$ in $(Y,+)$. Hence either $\mathcal{C}_{(R,Y)}(D)$ or $\mathcal{C}_{(R,Y)}(E)$ is a two-weight code. Let $W\in\{D,E\}$ such that $\mathcal{C}_{(R,Y)}(W)$ is a two-weight code. Then, $W$ generates $Q$ in $(Y,+)$. Hence for any $\alpha\in X$, $(\langle\alpha,\beta\rangle\mid \beta\in W)=0$ iff $(\langle\alpha,\beta\rangle\mid \beta\in B)=0$, iff $(\langle\alpha,y_i\rangle\mid i\in \Omega)=0$, establishing (4.6). Finally, (4.7) follows from (4.4) and (4.5), as desired.
\end{proof}

\setlength{\parindent}{2em}
Theorem 4.2, together with Propositions 4.1 and 4.2, gives a full classification of all the homogeneous two-weight codes whose partitions of codewords induced by homogeneous weight are reflexive. Leveraging the link between two-weight subsets and strongly regular graphs (see the discussion after Definition 3.1), these results also classify all the homogeneous two-weight codes which yield strongly regular graphs. We remark that in [11, Corollary 20], when $C$ is proper (i.e., $K=\{0\}$), a necessary and sufficient condition for $C$ to yield a strongly regular graph has been given in terms of the distance matrix of $C$. By contrast, Theorem 4.2 gives a more explicit necessary and sufficient condition which depends only on the values of $c(\beta)$, and hence is easier to verify. In addition, Theorem 4.2 does not require $K=\{0\}$, and hence applies to more cases.

\subsection{Duality of two-weight codes}

\setlength{\parindent}{2em}
In this subsection, let $B$ be a $U$-invariant two-weight subset of $(Y,+)$. By Theorem 4.1, there exists $\eta_1,\eta_2\in\mathbb{N}$ such that $\eta_1\neq \eta_2$ and $\{p(\alpha,B)\mid \alpha\in X-\{0\}\}=\{\eta_1,\eta_2\}$. Hence there uniquely exists $A\subseteq X-\{0\}$ such that for any $\alpha\in X-\{0\}$,
\begin{equation}
\begin{split}
p(\alpha,B)=\begin{cases}
\eta_1,&\alpha\in A;\\
\eta_2,&\alpha\not\in A.
\end{cases}
\end{split}
\end{equation}
Note that $(Y-\{0\})-B$ is a $U$-invariant two-weight subset of $(Y,+)$, and for any $\alpha\in X-\{0\}$,
\begin{equation}
\begin{split}
p(\alpha,(Y-\{0\})-B)=p(\alpha,Y-\{0\})-p(\alpha,B)=|Y|-p(\alpha,B)=\begin{cases}
|Y|-\eta_1,&\alpha\in A;\\
|Y|-\eta_2,&\alpha\not\in A.
\end{cases}
\end{split}
\end{equation}
By Theorem 4.1, $\Gamma\triangleq\{\{0\},B,(Y-\{0\})-B\}$ is a reflexive partition of $(Y,+)$, whose left dual partition with respect to $\chi\circ\langle~,~\rangle$ is given by $\Lambda\triangleq\{\{0\},A,(X-\{0\})-A\}$. By Proposition 3.2, both $A$ and $(X-\{0\})-A$ are $U$-invariant two-weight subsets of $(X,+)$. Parallel to (2) of Lemma 4.1, for any $\theta\in Y$, we have
\begin{equation}\whom(\langle\gamma,\theta\rangle\mid\gamma\in A)=|A|-\sum_{\gamma\in A}\chi(\langle\gamma,\theta\rangle)\in\mathbb{N}.\end{equation}
Hence there uniquely exists $\tau_1\in\mathbb{N}$, $\tau_2\in\mathbb{N}$ such that for any $\beta\in Y-\{0\}$,
\begin{equation}
\begin{split}
\whom(\langle\gamma,\beta\rangle\mid\gamma\in A)=\begin{cases}
\tau_1,&\beta\in B;\\
\tau_2,&\beta\not\in B.
\end{cases}
\end{split}
\end{equation}
In addition, for any $\beta\in Y-\{0\}$,
\begin{equation}
\begin{split}
\whom(\langle\gamma,\beta\rangle\mid\gamma\in (X-\{0\})-A)=\begin{cases}
|Y|-\tau_1,&\beta\in B;\\
|Y|-\tau_2,&\beta\not\in B.
\end{cases}
\end{split}
\end{equation}
The codes $\mathcal{D}_{(R,X)}(A)$ and $\mathcal{D}_{(R,X)}((X-\{0\})-A)$ are referred to as the duals of $\mathcal{C}_{(R,Y)}(B)$. By (4.11), $\mathcal{C}_{(R,Y)}(B)$ and $\mathcal{C}_{(R,Y)}((Y-\{0\})-B)$ are the duals of $\mathcal{D}_{(R,X)}(A)$ in a symmetric fashion. This recovers the dual of a two-weight code proposed in [28, Section 4] from a partition perspective. When $R$ is a field, this recovers the recursive construction of projective two-weight codes recently proposed in \cite{29,30}.

Now we derive various relations among the weights $\eta_1,\eta_2,\tau_1,\tau_2$. To this end, let $\rho:\Lambda\times\Gamma\longrightarrow \mathbb{C}$ and $\varepsilon:\Lambda\times\Gamma\longrightarrow \mathbb{C}$ be the left and right generalized Krawtchouk matrices of $(\Lambda,\Gamma)$ with respect to $\chi\circ\langle~,~\rangle$, respectively. By (4.2), (4.8), (4.10) and (4.11), we have
\begin{equation}\rho(A,B)=|B|-\eta_1,~\rho((X-\{0\})-A,B)=|B|-\eta_2,\end{equation}
\begin{equation}\varepsilon(A,B)=|A|-\tau_1,~\varepsilon(A,(Y-\{0\})-B)=|A|-\tau_2.\end{equation}
Equations (4.13) and (4.14), along with results in Section 3.2, imply the following proposition.

\setlength{\parindent}{0em}
\begin{proposition}
{\bf{(1)}}\,\,$|A|\eta_1=|B|\tau_1$, $|A|(|Y|-\eta_1)=(|Y|-|B|-1)\tau_2$.

{\bf{(2)}}\,\,$(|Y|-1-|A|)\eta_2=|B|(|Y|-\tau_1)=|B||Y|-|A|\eta_1=|Y|(|B|-|A|)+(|Y|-1-|B|)\tau_2$.

{\bf{(3)}}\,\,$(|A|-\tau_1)(\eta_2-\eta_1)=|Y|-\eta_2$, $(|A|-\tau_2)(\eta_1-\eta_2)=\eta_2$, $(\tau_2-\tau_1)(\eta_2-\eta_1)=|Y|$.

{\bf{(4)}}\,\,$\eta_1\eta_2=|Y|(|B|+(|B|-\eta_1)(|B|-\eta_2))$.

{\bf{(5)}}\,\,The following three equations hold true:
\begin{equation}|A|=\frac{(|Y|-1)\eta_2-|Y||B|}{\eta_2-\eta_1},~\tau_1=\frac{|Y|(\eta_2-|B|-1)}{\eta_2-\eta_1},~\tau_2=\frac{|Y|(\eta_2-|B|)}{\eta_2-\eta_1}.\end{equation}

{\bf{(6)}}\,\,$(\eta_2-\eta_1)\mid \eta_2$, $(\eta_2-\eta_1)\mid \eta_1$, $|Y|\mid\eta_1\eta_2$.

{\bf{(7)}}\,\,We have $0\leqslant\min(\eta_1,\eta_2)\leqslant|B|$ and $|B|+1\leqslant\max(\eta_1,\eta_2)\leqslant|Y|$.

{\bf{(8)}}\,\,$\max(\eta_1,\eta_2)=|B|+1$ if and only if $\min(\eta_1,\eta_2)=0$, if and only if $B\cup\{0\}\leqslant(Y,+)$, if and only if $B$ generates a proper subgroup of $(Y,+)$; moreover, $\mathcal{C}_{(R,Y)}(B)$ is a two-weight code if and only if $\min(\eta_1,\eta_2)\neq0$. Similarly, $\min(\eta_1,\eta_2)=|B|$ if and only if $\max(\eta_1,\eta_2)=|Y|$, if and only if $Y-B\leqslant(Y,+)$, if and only if $Y-B$ generates a proper subgroup of $(Y,+)$; moreover, $\mathcal{C}_{(R,Y)}((Y-\{0\})-B)$ is a two-weight code if and only if $\max(\eta_1,\eta_2)\neq|Y|$.

{\bf{(9)}}\,\,$\mathcal{D}_{(R,X)}(A)$ is a two-weight code if and only if $0\not\in\{\tau_1,\tau_2\}$, if and only if $\eta_1\not\in\{0,|Y|\}$, if and only if $\eta_2\not\in\{|B|,|B|+1\}$; similarly, $\mathcal{D}_{(R,X)}((X-\{0\})-A)$ is a two-weight code if and only if $|Y|\not\in\{\tau_1,\tau_2\}$, if and only if $\eta_2\not\in\{0,|Y|\}$, if and only if $\eta_1\not\in\{|B|,|B|+1\}$.

{\bf{(10)}}\,\,Suppose that $|A|=|B|$, and let $c\triangleq \sqrt{|Y|}$. Then, $c=|\eta_2-\eta_1|\in\mathbb{Z}^{+}$, and there exists $\pi\in\{-1,1\}$ such that $(c+\pi)\mid|B|$ and
\begin{equation}\tau_1=\eta_1=\frac{c|B|}{c+\pi}+\pi c,~\tau_2=\eta_2=\frac{c|B|}{c+\pi}.\end{equation}
Furthermore, if $|B|\neq c-1$, then both $\mathcal{C}_{(R,Y)}(B)$ and $\mathcal{D}_{(R,X)}(A)$ are two-weight codes.
\end{proposition}

\begin{proof}
With (4.13) and (4.14), (1) and (2) follow from (1), (2) of Proposition 3.4, (3) and (4) respectively follow from (2), (3) of Theorem 3.1, (5) follows from (3) of Proposition 3.4 together with (3), (6) follows from (3) and (4), (7) follows from the last assertion of (3) of Theorem 3.1, and (8) follows from Corollary 3.1 and (7). Now by (4.11), $\mathcal{D}_{(R,X)}(A)$ is a two-weight code iff $0\not\in\{\tau_1,\tau_2\}$. By (1) and (5), we have $\tau_1=0\Longleftrightarrow\eta_1=0\Longleftrightarrow\eta_2=|B|+1$ and $\tau_2=0\Longleftrightarrow\eta_1=|Y|\Longleftrightarrow\eta_2=|B|$, which establishes the first part of (9); moreover, the second part of (9) can be proven similarly. Finally, all the statements of (10) except the last one follow from Corollary 3.2; moreover, if $|B|\neq c-1$, then (4.16) implies that $\tau_1=\eta_1>0$ and $\tau_2=\eta_2>0$, which further yields the desired result.
\end{proof}

\setlength{\parindent}{2em}
We remark that (1), (3), (5), (6) recover [28, Theorem 15] and [11, Corollary 26], and extend [10, Corollaries 14--16] which have been established for regular codes. In the next two subsections, we will apply Proposition 4.3 to two-weight codes over fields and study their minimality.

\subsection{Some applications of Proposition 4.3 to minimal two-weight Hamming metric codes over finite fields}
\setlength{\parindent}{2em}
Throughout this subsection, let $\mathbb{F}$ be a finite field with $|\mathbb{F}|=q$, $k\in\mathbb{Z}^{+}$ with $k\geqslant2$, $X$ and $Y$ be $k$-dimensional $\mathbb{F}$-vector spaces, and let $\langle~,~\rangle:X\times Y\longrightarrow \mathbb{F}$ be a non-degenerate $\mathbb{F}$-bilinear map. For any $P\subseteq X$ and $Q\subseteq Y$, define $P^{\bot}$ and ${^{\bot}Q}$ as in (2.11). Note that for any $B\subseteq Y$ and $\alpha\in X$, the Hamming support of the codeword $(\langle\alpha,\beta\rangle\mid\beta\in B)\in\mathcal{C}_{(\mathbb{F},Y)}(B)$ is equal to $B-\{\alpha\}^{\bot}$; similarly, for any $A\subseteq X$ and $\theta\in Y$, we have $\supp(\langle\gamma,\theta\rangle\mid\gamma\in A)=A-{^{\bot}\{\theta\}}$. Note that if $B\subseteq Y$ is $(\mathbb{F}-\{0\})$-invariant and $\chi$ is a non-trivial additive character of $\mathbb{F}$, then by (2.14) and (4.2), for any $\alpha\in X$, it holds that
\begin{equation}
\frac{\wt(\langle\alpha,\beta\rangle\mid\beta\in B)}{q-1}=\frac{\whom(\langle\alpha,\beta\rangle\mid\beta\in B)}{q}=\frac{1}{q}\left(|B|-\sum_{\beta\in B}\chi(\langle\alpha,\beta\rangle)\right).
\end{equation}
Now let $B$ be an $(\mathbb{F}-\{0\})$-invariant two-weight subset of $(Y,+)$. By Theorem 4.1 and (4.17), we have $|\{\wt(\langle\alpha,\beta\rangle\mid\beta\in B)\mid \alpha\in X,\alpha\neq0\}|=2$, which further implies that
\begin{equation}
2=|\{|B-\{\alpha\}^{\bot}|\mid \alpha\in X,\alpha\neq0\}|=|\{|B-V|\mid V\leqslant_{\mathbb{F}}Y,\dim_{\mathbb{F}}(V)=k-1\}|.
\end{equation}
Let $w_1,w_2\in\mathbb{N}$ such that $\{(q-1)w_1,(q-1)w_2\}=\{|B-V|\mid V\leqslant_{\mathbb{F}}Y,\dim_{\mathbb{F}}(V)=k-1\}$ (and hence $w_1\neq w_2$), and let $A\subseteq X-\{0\}$ such that for any $\alpha\in X-\{0\}$,
\begin{equation}
\begin{split}
|B-\{\alpha\}^{\bot}|=\wt(\langle\alpha,\beta\rangle\mid\beta\in B)=\begin{cases}
(q-1)w_1,&\alpha\in A;\\
(q-1)w_2,&\alpha\not\in A.
\end{cases}
\end{split}
\end{equation}
By (2.14) and (4.11), there uniquely exists $e_1,e_2\in\mathbb{N}$ such that for any $\beta\in Y-\{0\}$,
\begin{equation}
\begin{split}
|A-{^{\bot}\{\beta\}}|=\wt(\langle\alpha,\beta\rangle\mid\alpha\in A)=\begin{cases}
(q-1)e_1,&\beta\in B;\\
(q-1)e_2,&\beta\not\in B.
\end{cases}
\end{split}
\end{equation}
With (4.19) and (4.20), (4), (5), (8) of Proposition 4.3 imply the following corollary.

\setlength{\parindent}{0em}
\begin{corollary}
{\bf{(1)}}\,\,$w_1w_2=q^{k-2}(|B|+(|B|-qw_1)(|B|-qw_2))$ (see [12, Equation 3.10]);\vspace*{1mm}

{\bf{(2)}}\,\,$|A|=\frac{(q^{k}-1)w_2-q^{k-1}|B|}{w_2-w_1}$, $e_1=\frac{q^{k-1}w_2-q^{k-2}|B|-q^{k-2}}{w_2-w_1}$, $e_2=\frac{q^{k-1}w_2-q^{k-2}|B|}{w_2-w_1}$ (see [12, Corollary 5.6] and [30, Theorem 19 (1)]);\vspace*{1mm}

{\bf{(3)}}\,\,$\min(w_1,w_2)\leqslant\lfloor\frac{|B|}{q}\rfloor<\max(w_1,w_2)\leqslant\min(\frac{|B|}{q-1},q^{k-1})$. Moreover, $\min(w_1,w_2)=\frac{|B|}{q}$ if and only if $\max(w_1,w_2)=q^{k-1}$, if and only if $Y-B\leqslant_{\mathbb{F}}Y$ (see [30, Theorem 17]).

{\bf{(4)}}\,\,$\max(w_1,w_2)=\frac{|B|+1}{q}$ if and only if $\min(w_1,w_2)=0$, if and only if $B\cup\{0\}\leqslant_{\mathbb{F}}Y$.
\end{corollary}

\setlength{\parindent}{2em}
As in Section 4.2, $\mathcal{C}_{(\mathbb{F},X)}(A)$ and $\mathcal{C}_{(\mathbb{F},X)}((X-\{0\})-A)$ are the duals of $\mathcal{C}_{(\mathbb{F},Y)}(B)$. We will study the minimality of these codes, and we begin with the following divisible relation.

\setlength{\parindent}{0em}
\begin{proposition}
$q^{k-2}\mid w_1w_2$. Moreover, $q^{k-1}\mid w_1w_2$ if and only if $|B|\equiv0~or -1~(\bmod~q)$. In particular, if $q=2$, then $2^{k-1}\mid w_1w_2$.
\end{proposition}

\begin{proof}
By (1) of Corollary 4.2, we have $q^{k-2}\mid w_1w_2$. Moreover, noticing that $q$ is a prime power, we have $q^{k-1}\mid w_1w_2$ iff $q\mid(|B|+(|B|-qw_1)(|B|-qw_2))$, iff $q\mid(|B|+|B|^{2})$, iff either $q\mid|B|$ or $q\mid(|B|+1)$, which further establishes the desired result.
\end{proof}

\begin{remark}
Proposition 4.4 is tight in the sense that when $\mathcal{C}_{(\mathbb{F},Y)}(B)$ is a minimal code, it is possible that $q^{k-1}\mid w_1w_2$ yet $q^{k}\nmid w_1w_2$ (see Example 4.3 and Theorem 5.2), and on the other hand, it is also possible that $q^{k}\mid w_1w_2$ (see, e.g., Corollary 5.2).
\end{remark}

\setlength{\parindent}{0em}
\begin{proposition}
If $w_1<w_2$, then we have $e_1<e_2\leqslant q^{k-1}$, $w_1\leqslant\lfloor\frac{|B|}{q}\rfloor$, $w_2\geqslant\lfloor\frac{|B|}{q}\rfloor+1$, and the following two equations hold true:
\begin{equation}\frac{e_1}{e_2}\leqslant1-\frac{1}{q}\Longleftrightarrow w_2=\left\lfloor\frac{|B|}{q}\right\rfloor+1,\end{equation}
\begin{equation}\frac{q^{k-1}-e_2}{q^{k-1}-e_1}\leqslant1-\frac{1}{q}\Longleftrightarrow w_1=\left\lfloor\frac{|B|}{q}\right\rfloor.\end{equation}
\end{proposition}

\begin{proof}
By (2), (3) of Corollary 4.2 and (4.20), we have $e_1<e_2\leqslant q^{k-1}$, $w_1\leqslant\lfloor\frac{|B|}{q}\rfloor$ and $w_2\geqslant\lfloor\frac{|B|}{q}\rfloor+1$. Next, by (2) of Corollary 4.2, we have
\begin{eqnarray*}
\begin{split}
\frac{e_1}{e_2}\leqslant1-\frac{1}{q}&\Longleftrightarrow \frac{q w_2-|B|-1}{q w_2-|B|}\leqslant1-\frac{1}{q}\Longleftrightarrow w_2\leqslant\frac{|B|}{q}+1\Longleftrightarrow w_2=\left\lfloor\frac{|B|}{q}\right\rfloor+1,
\end{split}
\end{eqnarray*}
establishing (4.21), as desired. Finally, (4.22) follows from a similar verification.
\end{proof}

\setlength{\parindent}{2em}
Now we establish equivalence relations among the upper bound $\lfloor\frac{|B|}{q}\rfloor$ of $\min(w_1,w_2)$, the lower bound $\lfloor\frac{|B|}{q}\rfloor+1$ of $\max(w_1,w_2)$ and minimality of the codes $\mathcal{C}_{(\mathbb{F},X)}(A)$ and $\mathcal{C}_{(\mathbb{F},X)}((X-\{0\})-A)$. The following theorem is the main result of this subsection.

\setlength{\parindent}{0em}
\begin{theorem}
Suppose that $w_1<w_2$. Then, $\mathcal{C}_{(\mathbb{F},X)}(A)$ is a two-weight code satisfying the Ashikhmin-Barg condition if and only if $w_2\neq\lfloor\frac{|B|}{q}\rfloor+1$. Similarly, $\mathcal{C}_{(\mathbb{F},X)}((X-\{0\})-A)$ is a two-weight code satisfying the Ashikhmin-Barg condition if and only if $w_1\neq\lfloor\frac{|B|}{q}\rfloor$.
\end{theorem}

\begin{proof}
We only prove the first assertion and the proof of the second one is similar. By (4.20) and Proposition 4.5, we have $\{\wt(\theta)\mid\theta\in\mathcal{C}_{(\mathbb{F},X)}(A)\}=\{0,(q-1)e_1,(q-1)e_2\}$ and $(q-1)e_1<(q-1)e_2$. Hence from (4.21), we deduce that $\mathcal{C}_{(\mathbb{F},X)}(A)$ is a two-weight code satisfying the Ashikhmin-Barg condition iff $(q-1)e_1\neq0$ and $\frac{(q-1)e_1}{(q-1)e_2}>1-\frac{1}{q}$, iff $\frac{e_1}{e_2}>1-\frac{1}{q}$, iff $w_2\neq\lfloor\frac{|B|}{q}\rfloor+1$, as desired.
\end{proof}

\setlength{\parindent}{2em}
In the next theorem, we consider the case $|A|=|B|$.

\setlength{\parindent}{0em}
\begin{theorem}
Suppose that $|A|=|B|$, and let $c\triangleq k/2$. Then, we have $(w_2-w_1)^{2}=q^{k-2}$, and there exists $\pi\in\{-1,1\}$ such that $(q^{c}+\pi)\mid |B|$ and
\begin{equation}e_1=w_1=\frac{q^{c-1}\cdot|B|}{q^{c}+\pi}+\pi q^{c-1},~e_2=w_2=\frac{q^{c-1}\cdot|B|}{q^{c}+\pi}.\end{equation}
Further assume that $|B|\neq q^{c}-1$. Then, both $\mathcal{C}_{(\mathbb{F},Y)}(B)$ and $\mathcal{C}_{(\mathbb{F},X)}(A)$ are $k$-dimensional two-weight codes over $\mathbb{F}$, and the following two statements hold true:

{\bf{(1)}}\,\,If $\pi=-1$, then for any $r\in\mathbb{N}$ with $\frac{|B|}{q^{c}-1}>q^{r}$, both $\mathcal{C}_{(\mathbb{F},Y)}(B)$ and $\mathcal{C}_{(\mathbb{F},X)}(A)$ are $r$-minimal;

{\bf{(2)}}\,\,If $\pi=1$, then for any $r\in\mathbb{N}$ with $\frac{|B|}{q^{c}+1}\geqslant q^{r}$, both $\mathcal{C}_{(\mathbb{F},Y)}(B)$ and $\mathcal{C}_{(\mathbb{F},X)}(A)$ are $r$-minimal.
\end{theorem}

\begin{proof}
All the desired results except the last two statements follow from (10) of Proposition 4.3. Moreover, statements (1) and (2) follow from Lemma 2.3 and (4.23), along with some straightforward computation which we omit.
\end{proof}

\setlength{\parindent}{2em}
Theorem 4.4 is quite general in the sense that the assumption $|A|=|B|$ is satisfied in various cases (see, e.g., Example 3.1 and all the results and examples in Section 5). In the following example, we consider two-weight codes obtained in \cite{20}, which satisfy the assumption $|A|=|B|$ (see [20, Theorem 2 and Table II]). Note that the codes in \cite{20} were over prime fields, which we naturally extend them to an arbitrary finite field, and we also give additional information on $r$-minimality of the codes. To begin with, recall that if $\mathbb{E}$ is a finite field extension of $\mathbb{F}$ with $|\mathbb{E}|=q^{k}$, then the \textit{trace map} $\Tr:\mathbb{E}\longrightarrow\mathbb{F}$ is defined as $\Tr(x)=\sum_{i=0}^{k-1}x^{q^{i}}$ (see [32, Definition 2.22]).

\begin{example}
Suppose that $q$ is odd, $k$ is even, $\mathbb{E}$ is a finite field extension of $\mathbb{F}$ with $|\mathbb{E}|=q^{k}$, $c\triangleq k/2$, and let $D=\{x\in\mathbb{E}-\{0\}\mid \Tr(x^{2})=0\}$. Following \cite{20}, there exists $\pi\in\{-1,1\}$ such that $\sum_{x\in\mathbb{E}}\chi(\Tr(x^{2}))=-\pi q^{c}$, $|D|=q^{k-1}-\pi(q-1)q^{c-1}-1$, and for any $a\in\mathbb{E}-\{0\}$,
\begin{equation}
\begin{split}
\frac{\wt(\Tr(ax)\mid x\in D)}{q-1}=\begin{cases}
q^{k-2},&a\in D;\vspace*{2mm}\\
q^{k-2}-\pi q^{c-1},&a\not\in D.
\end{cases}
\end{split}
\end{equation}
By Theorem 4.4, $\mathcal{C}_{(\mathbb{F},\mathbb{E})}(D)$ is $(c-2)$-minimal if $(\pi=1$, $k\geqslant4$), and is $(c-1)$-minimal if $\pi=-1$. Next, consider $C\triangleq\{x\in\mathbb{E}\mid \Tr(x^{2})\neq0\}$. By (4.24) and Theorem 4.4, $\mathcal{C}_{(\mathbb{F},\mathbb{E})}(C)$ is a $k$-dimensional $(c-1)$-minimal two-weight code over $\mathbb{F}$, and for any $a\in\mathbb{E}-\{0\}$,
\begin{eqnarray*}
\begin{split}
\frac{\wt(\Tr(ax)\mid x\in C)}{q-1}=\begin{cases}
q^{k-1}-q^{k-2}+\pi q^{c-1},&a\in C;\vspace*{2mm}\\
q^{k-1}-q^{k-2},&a\not\in C.
\end{cases}
\end{split}
\end{eqnarray*}
We refer the reader to \cite{20} for the exact value of $\pi$.
\end{example}

\subsection{A general criterion for minimality of two-weight codes}

\setlength{\parindent}{2em}
In this subsection, we prove that with a very mild additional assumption, for any two-weight code obtained from an $(\mathbb{F}-\{0\})$-invariant defining set $D$, either $D$ or its complement yields a minimal two-weight code which satisfies the Ashikhmin-Barg condition. We begin with the following lemma.

\setlength{\parindent}{0em}
\begin{lemma}
Let $\mathbb{F}$ be a finite field with $|\mathbb{F}|=q$, $Y$ be a finite dimensional $\mathbb{F}$-vector space with $\dim_{\mathbb{F}}(Y)=k\geqslant3$, $E$ be an  $(\mathbb{F}-\{0\})$-invariant two-weight subset of $(Y,+)$, and suppose that $z\in\mathbb{N}$ and $\left\{|E-V|\mid V\leqslant_{\mathbb{F}}Y,\dim_{\mathbb{F}}(V)=k-1\right\}=\{(q-1)z,(q-1)(z+1)\}$. Then, $E\in\{I-\{0\},Y-I\}$ for some $I\leqslant_{\mathbb{F}}Y$ with $\dim_{\mathbb{F}}(I)=1$.
\end{lemma}

\begin{proof}
This is a special case of either [6, Theorem 3] or [31, Theorem 5]. We note that if $q=2$, then the lemma can be alternatively established by using Proposition 4.4. Indeed, from $2^{k-1}\mid z(z+1)$ and $0\leqslant z<z+1\leqslant2^{k-1}$, we deduce that either $z=0$ or $z+1=2^{k-1}$, which, together with (3), (4) of Corollary 4.2, implies that $|E|\in\{1,2^{k}-2\}$, as desired.
\end{proof}

\setlength{\parindent}{2em}
We are ready to state and prove the main result of this subsection.

\setlength{\parindent}{0em}
\begin{theorem}
Let $\mathbb{F}$ be a finite field with $|\mathbb{F}|=q$, $Y$ be a finite dimensional $\mathbb{F}$-vector space with $\dim_{\mathbb{F}}(Y)=k\geqslant3$, $D$ be an  $(\mathbb{F}-\{0\})$-invariant two-weight subset of $(Y,+)$, and let $v_1\in\mathbb{N}$, $v_2\in\mathbb{N}$ such that $v_1<v_2$ and $\left\{|D-V|\mid V\leqslant_{\mathbb{F}}Y,\dim_{\mathbb{F}}(V)=k-1\right\}=\{(q-1)v_1,(q-1)v_2\}$. Assume that $D\not\in\{M-\{0\},Y-M\}$ for any $M\leqslant_{\mathbb{F}}Y$ with $\dim_{\mathbb{F}}(M)=k-1$. Then, we have
\begin{equation}\max\left(\,\frac{v_1}{v_2}~,~\frac{q^{k-1}-v_2}{q^{k-1}-v_1}\,\right)>1-\frac{1}{q}.\end{equation}
Consequently, at least one of $\mathcal{C}_{(\mathbb{F}, Y)}(D)$ and $\mathcal{C}_{(\mathbb{F}, Y)}((Y-\{0\})-D)$ is a $k$-dimensional minimal two-weight code over $\mathbb{F}$ that satisfies the Ashikhmin-Barg condition.
\end{theorem}

\begin{proof}
Let $\langle~,~\rangle:Y\times Y\longrightarrow \mathbb{F}$ be a non-degenerate symmetric $\mathbb{F}$-bilinear map; moreover, for any $U\subseteq Y$, set $U^{\bot}\triangleq\{\beta\in Y\mid\forall~\alpha\in U:\langle\alpha,\beta\rangle=0\}$. Let $E\subseteq Y-\{0\}$ such that $|D-\{\alpha\}^{\bot}|=(q-1)v_1$ for all $\alpha\in E$, and $|D-\{\alpha\}^{\bot}|=(q-1)v_2$ for all $\alpha\in (Y-\{0\})-E$. By (4.20), there exists $u_1,u_2\in\mathbb{N}$ such that $|E-\{\beta\}^{\bot}|=(q-1)u_1$ for all $\beta\in D$, and $|E-\{\beta\}^{\bot}|=(q-1)u_2$ for all $\beta\in(Y-\{0\})-D$. Now suppose by way of contradiction that (4.25) does not hold. Then, by Proposition 4.5, we have $u_2=\lfloor\frac{|E|}{q}\rfloor+1=u_1+1$, which, together with Lemma 4.2, implies that $E\in\{I-\{0\},Y-I\}$ for some $I\leqslant_{\mathbb{F}}Y$ with $\dim_{\mathbb{F}}(I)=1$, which further implies that $D\in\{I^{\bot}-\{0\},Y-I^{\bot}\}$ and $\dim_{\mathbb{F}}(I^{\bot})=k-1$, a contradiction, as desired. Consequently, if $v_1/v_2>1-q^{-1}$ (\textit{resp}. $(q^{k-1}-v_2)/(q^{k-1}-v_1)>1-q^{-1}$), then $\mathcal{C}_{(\mathbb{F},Y)}(D)$ (\textit{resp}. $\mathcal{C}_{(\mathbb{F}, Y)}((Y-\{0\})-D)$) is a $k$-dimensional minimal two-weight code over $\mathbb{F}$ that satisfies the Ashikhmin-Barg condition, as desired.
\end{proof}

\setlength{\parindent}{2em}
We remark that it is indeed possible that one of $\mathcal{C}_{(\mathbb{F},Y)}(D)$ and $\mathcal{C}_{(\mathbb{F},Y)}((Y-\{0\})-D)$ is a $k$-dimensional two-weight code which is not minimal, as detailed in the following example.

\setlength{\parindent}{0em}
\begin{example}
Let $\mathbb{F}$ be a binary field, and let $B=\{\beta\in\mathbb{F}^{4}\mid\wt(\beta)\in\{1,2\}\}$, $D=\{\beta\in\mathbb{F}^{4}\mid\wt(\beta)\in\{3,4\}\}$, $A=\{\alpha\in\mathbb{F}^{4}\mid\wt(\alpha)\in\{2,3\}\}$, $C=\{\alpha\in\mathbb{F}^{4}\mid\wt(\alpha)\in\{1,4\}\}$. Then, $\mathcal{C}_{(\mathbb{F},\mathbb{F}^{4})}(A)$, $\mathcal{C}_{(\mathbb{F},\mathbb{F}^{4})}(B)$, $\mathcal{C}_{(\mathbb{F},\mathbb{F}^{4})}(C)$, $\mathcal{C}_{(\mathbb{F},\mathbb{F}^{4})}(D)$ are $4$-dimensional two-weight codes over $\mathbb{F}$. More precisely, let $\langle~,~\rangle$ denote the standard inner product. Then, for any $\alpha\in\mathbb{F}^{4}-\{0\}$,
\begin{eqnarray*}
\begin{split}
\wt(\langle\alpha,\beta\rangle\mid\beta\in B)=\begin{cases}
6,&\alpha\in A;\\
4,&\alpha\in C;
\end{cases}
\end{split}
\begin{split}~~~~
\wt(\langle\alpha,\beta\rangle\mid\beta\in D)=\begin{cases}
2,&\alpha\in A;\\
4,&\alpha\in C.
\end{cases}
\end{split}
\end{eqnarray*}
And for any $\beta\in\mathbb{F}^{4}-\{0\}$,
\begin{eqnarray*}
\begin{split}
\wt(\langle\gamma,\beta\rangle\mid\gamma\in A)=\begin{cases}
6,&\beta\in B;\\
4,&\beta\in D;
\end{cases}
\end{split}~~~~
\begin{split}
\wt(\langle\gamma,\beta\rangle\mid\gamma\in C)=\begin{cases}
2,&\beta\in B;\\
4,&\beta\in D.
\end{cases}
\end{split}
\end{eqnarray*}
Hence $\mathcal{C}_{(\mathbb{F},\mathbb{F}^{4})}(A)$ and $\mathcal{C}_{(\mathbb{F},\mathbb{F}^{4})}(B)$ are minimal codes satisfying the Ashikhmin-Barg condition. On the other hand, $\mathcal{C}_{(\mathbb{F},\mathbb{F}^{4})}(C)$ and $\mathcal{C}_{(\mathbb{F},\mathbb{F}^{4})}(D)$ are not minimal. Indeed, let $\eta=(1,1,1,1)$. Then, for any $\theta\in\mathbb{F}^{4}$ with $\wt(\theta)=2$, we have $\emptyset\neq\supp(\langle\gamma,\theta\rangle\mid\gamma\in C)\subsetneqq\supp(\langle\gamma,\eta\rangle\mid\gamma\in C)$ and $\emptyset\neq\supp(\langle\theta,\beta\rangle\mid\beta\in D)\subsetneqq\supp(\langle\eta,\beta\rangle\mid\beta\in D)$.
\end{example}

\section{Two-weight codes from partitions induced by Hamming weight, rank weight and multiplicative subgroups of finite fields}

\subsection{Two-weight codes from Hamming partitions}
\setlength{\parindent}{2em}
In this subsection, we obtain two-weight codes (both over rings and fields) from partitions induced by parity of Hamming weights of elements. We begin with the following general result on partitions of finite abelian groups, in which we follow the notations in (1) of Example 2.1.

\setlength{\parindent}{0em}
\begin{theorem}
Let $\Omega$ be a nonempty finite set with $|\Omega|=n$, $q\in\mathbb{Z}^{+}$, $(H_{i}\mid i\in \Omega)$ be a family of finite abelian groups such that $|H_{i}|=q$ for all $i\in \Omega$, and let $Y=\prod_{i\in \Omega}H_{i}$. For any $\beta\in Y$, set $\wt(\beta)\triangleq|\{i\in\Omega\mid \beta_i\neq1_{H_{i}}\}|$. For any $i\in \Omega$, fix a non-degenerate pairing $\pi_{i}:H_{i}\times H_{i} \longrightarrow \mathbb{C}^{\ast}$. Define $f:Y\times Y\longrightarrow \mathbb{C}^{\ast}$ as $f(\alpha,\beta)=\prod_{i\in \Omega}\pi_{i}(\alpha_{i},\beta_{i})$. Let $B=\{\beta\in Y\mid\wt(\beta)\equiv1\,(\bmod\,2)\}$. Then, we have $|B|=\frac{1}{2}(q^{n}-(2-q)^{n})$, and for any $\alpha\in Y-\{1_Y\}$ with $s\triangleq\wt(\alpha)$, it holds that
\begin{equation}\sum_{\beta\in B}f(\alpha,\beta)=(-1)^{n-s+1}2^{s-1}(q-2)^{n-s}.\end{equation}
Further assume that $n\geqslant2$. Let $\Gamma=\{\{1_Y\},B,(Y-\{1_Y\})-B\}$, and let $\Lambda$ be the left dual partition of $\Gamma$ with respect to $f$. Then, the following three statements hold true:

{\bf{(1)}}\,\,If $q=2$, then $B$ is a two-weight subset of $Y$; more precisely, for any $\alpha\in Y-\{1_Y\}$,
\begin{eqnarray*}
\begin{split}
\sum_{\beta\in B}f(\alpha,\beta)=\begin{cases}
0,&1\leqslant\wt(\alpha)\leqslant n-1;\\
-2^{n-1},&\wt(\alpha)=n;
\end{cases}
\end{split}
\end{eqnarray*}
{\bf{(2)}}\,\,If $q=4$, then $B$ is a two-weight subset of $Y$ and $\Lambda=\Gamma$; more precisely, for any $\alpha\in Y-\{1_Y\}$,
$$\sum_{\beta\in B}f(\alpha,\beta)=(-1)^{n-\wt(\alpha)+1}\cdot2^{n-1};$$
{\bf{(3)}}\,\,If $q\geqslant3$, $q\neq4$, then for any $\alpha,\gamma\in Y-\{1_Y\}$, $\alpha\sim_{\Lambda}\gamma\Longleftrightarrow\wt(\alpha)=\wt(\gamma)$.
\end{theorem}

\begin{proof}
First of all, we have
$$|B|=\sum_{(i\in\{0,1,\dots,n\},2\nmid i)}\binom{n}{i}(q-1)^{i}=\frac{1}{2}(q^{n}-(2-q)^{n}),$$
as desired. Now let $\alpha\in Y-\{1_Y\}$ with $s\triangleq\wt(\alpha)$. By (2.5), we have
\begin{eqnarray*}
\begin{split}
\sum_{\beta\in B}f(\alpha,\beta)&=\sum_{(t\in\{0,1,\dots,n\},2\nmid t)}\sum_{i=0}^{t}(-1)^{i}\binom{s}{i}\binom{n-s}{t-i}(q-1)^{t-i}\\
&=\sum_{i=0}^{n}(-1)^{i}\binom{s}{i}\left(\sum_{(t\in\{i,\dots,n\},2\nmid t)}\binom{n-s}{t-i}(q-1)^{t-i}\right)\\
&=\sum_{i=0}^{s}(-1)^{i}\binom{s}{i}\left(\sum_{(j\in\{0,1,\dots,n-s\},2\nmid (i+j))}\binom{n-s}{j}(q-1)^{j}\right)\\
&=\left(\sum_{(i\in\{0,1,\dots,s\},2\mid i)}\binom{s}{i}\right)\left(\sum_{(j\in\{0,1,\dots,n-s\},2\nmid j)}\binom{n-s}{j}(q-1)^{j}\right)\\
&\,\,\,\,\,\,-\left(\sum_{(i\in\{0,1,\dots,s\},2\nmid i)}\binom{s}{i}\right)\left(\sum_{(j\in\{0,1,\dots,n-s\},2\mid j)}\binom{n-s}{j}(q-1)^{j}\right)\\
&=2^{s-1}\cdot\frac{1}{2}(q^{n-s}-(2-q)^{n-s})-2^{s-1}\cdot\frac{1}{2}(q^{n-s}+(2-q)^{n-s})\\
&=(-1)^{n-s+1}2^{s-1}(q-2)^{n-s},
\end{split}
\end{eqnarray*}
establishing (5.1), which further implies the rest statements.
\end{proof}

\setlength{\parindent}{2em}
From Theorem 5.1, the case $q=4$ is of particular interest for two-weight codes. In the next corollary, we consider two-weight codes over rings of cardinality $4$. Recall from Example 2.2 that all such rings are commutative and are Frobenius rings, and we use $\langle~,~\rangle$ to denote the standard product.

\setlength{\parindent}{0em}
\begin{corollary}
Let $R$ be a finite ring with $|R|=4$, $n\in\mathbb{Z}^{+}$ with $n\geqslant2$, $B=\{\beta\in R^{n}\mid\wt(\beta)\equiv1\,(\bmod\,2)\}$, $D=\{\beta\in R^{n}\mid\beta\neq0,\wt(\beta)\equiv0\,(\bmod\,2)\}$. Then, we have $|B|=2^{2n-1}+(-2)^{n-1}$, $|D|=2^{2n-1}-(-2)^{n-1}-1$, and the following two statements hold true:

{\bf{(1)}}\,\,$\mathcal{C}_{(R,R^{n})}(B)$ is a two-weight code. More precisely, for any $\alpha\in R^{n}-\{0\}$,
\begin{eqnarray*}
\begin{split}
\whom(\langle\alpha,\beta\rangle\mid\beta\in B)=\begin{cases}
2^{2n-1}-(-2)^{n},&\alpha\in B;\\
2^{2n-1},&\alpha\in D;
\end{cases}
\end{split}
\end{eqnarray*}

{\bf{(2)}}\,\,$\mathcal{C}_{(R,R^{n})}(D)$ is a two-weight code. More precisely, for any $\alpha\in R^{n}-\{0\}$,
\begin{eqnarray*}
\begin{split}
\whom(\langle\alpha,\beta\rangle\mid\beta\in D)=\begin{cases}
2^{2n-1}+(-2)^{n},&\alpha\in B;\\
2^{2n-1},&\alpha\in D.
\end{cases}
\end{split}
\end{eqnarray*}
\end{corollary}

\begin{proof}
The cardinalities of $B$ and $D$ follow from Theorem 5.1. Moreover, (1) follows from (4.2) and (2) of Theorem 5.1, and (2) follows from (4.9) and (1), as desired.
\end{proof}

\setlength{\parindent}{2em}
We remark that when $R=\mathbb{Z}_4$ and $n=2$, codes related to those in Corollary 5.1 have been proposed in [11, Example 3]. Moreover, with Lemma 2.3 and (2.14), Corollary 5.1 further implies the following result on two-weight codes over fields.

\setlength{\parindent}{0em}
\begin{corollary}
Let $\mathbb{F}$ be a finite field with $|\mathbb{F}|=4$, $n\in\mathbb{Z}^{+}$ with $n\geqslant2$, and let $B=\{\beta\in \mathbb{F}^{n}\mid\wt(\beta)\equiv1\,(\bmod\,2)\}$, $D=\{\beta\in \mathbb{F}^{n}\mid\beta\neq0,\wt(\beta)\equiv0\,(\bmod\,2)\}$. Then, the following two statements hold true:

{\bf{(1)}}\,\,$\mathcal{C}_{(\mathbb{F},\mathbb{F}^{n})}(B)$ is an $n$-dimensional $\lfloor\frac{n-1}{2}\rfloor$-minimal code over $\mathbb{F}$. Moreover, for any $\alpha\in\mathbb{F}^{n}-\{0\}$,
\begin{eqnarray*}
\begin{split}
\frac{\wt(\langle\alpha,\beta\rangle\mid\beta\in B)}{3}=\begin{cases}
2^{2n-3}-(-2)^{n-2},&\alpha\in B;\\
2^{2n-3},&\alpha\in D;
\end{cases}
\end{split}
\end{eqnarray*}

{\bf{(2)}}\,\,$\mathcal{C}_{(\mathbb{F},\mathbb{F}^{n})}(D)$ is an $n$-dimensional $\lfloor\frac{n-2}{2}\rfloor$-minimal code over $\mathbb{F}$. Moreover, for any $\alpha\in\mathbb{F}^{n}-\{0\}$,
\begin{eqnarray*}
\begin{split}
\frac{\wt(\langle\alpha,\beta\rangle\mid\beta\in D)}{3}=\begin{cases}
2^{2n-3}+(-2)^{n-2},&\alpha\in B;\\
2^{2n-3},&\alpha\in D.
\end{cases}
\end{split}
\end{eqnarray*}
\end{corollary}

\subsection{Two-weight codes from rank partitions}
\setlength{\parindent}{2em}
Let $\mathbb{F}$ be a finite field with $|\mathbb{F}|=q$. In this subsection, we obtain two-weight codes from partitions induced by rank weight, and we follow the notations in (2) of Example 2.1. We begin with the following proposition, in which we give an alternative expression of Krawtchouk coefficients of rank partitions.

\setlength{\parindent}{0em}
\begin{proposition}
Let $\chi$ be a non-trivial additive character of $\mathbb{F}$, $m,n\in\mathbb{Z}^{+}$, $Y=\Mat_{(m,n)}(\mathbb{F})$, and let $\alpha\in Y$ with $s\triangleq\rank(\alpha)$. Then, for any $t\in\{0,1,\dots,m\}$, it holds that
$$\sum_{(\beta\in Y,\rank(\beta)=t)}\chi(\langle\alpha,\beta\rangle)=\sum_{l=0}^{t}(-1)^{t-l}q^{\binom{t-l}{2}+sl}\begin{bmatrix}s\\t-l\end{bmatrix}\begin{bmatrix}m-s\\l\end{bmatrix}\left(\prod_{i=0}^{l-1}(q^{n-s}-q^{i})\right).$$
\end{proposition}

\begin{proof}
First of all, for any $i\in\{0,1,\dots,t\}$ with $i\leqslant m-s$, by the $q$-analogue of the Chu-Vandermonde identity (see [41, Pages 135 and 190, Exercise 100]), we have
\begin{eqnarray*}
\begin{split}
\begin{bmatrix}m-i\\t-i\end{bmatrix}\begin{bmatrix}m-s\\i\end{bmatrix}&=\left(\sum_{j=0}^{t-i}\begin{bmatrix}s\\t-i-j\end{bmatrix}\begin{bmatrix}m-i-s\\j\end{bmatrix}q^{(s-(t-i)+j)j}\right)\begin{bmatrix}m-s\\i\end{bmatrix}\\
&=\sum_{l=i}^{t}\begin{bmatrix}m-s\\i\end{bmatrix}\begin{bmatrix}m-s-i\\l-i\end{bmatrix}\begin{bmatrix}s\\t-l\end{bmatrix}q^{(s-t+l)(l-i)}\\
&=\sum_{l=i}^{t}\begin{bmatrix}m-s\\l\end{bmatrix}\begin{bmatrix}l\\i\end{bmatrix}\begin{bmatrix}s\\t-l\end{bmatrix}q^{(s-t+l)(l-i)};
\end{split}
\end{eqnarray*}
moreover, the above equation also holds true for any $i\in\{m-s+1,\dots,t\}$ as both sides are equal to $0$. It then follows from the $q$-binomial theorem [41, Equation (1.87)] and (2.6) that
\begin{eqnarray*}
\begin{split}
\sum_{(\beta\in Y,\rank(\beta)=t)}\chi(\langle\alpha,\beta\rangle)&=\sum_{i=0}^{t}(-1)^{t-i}q^{ni+\binom{t-i}{2}}\left(\sum_{l=i}^{t}\begin{bmatrix}m-s\\l\end{bmatrix}\begin{bmatrix}l\\i\end{bmatrix}\begin{bmatrix}s\\t-l\end{bmatrix}q^{(s-t+l)(l-i)}\right)\\
&=\sum_{l=0}^{t}\begin{bmatrix}m-s\\l\end{bmatrix}\begin{bmatrix}s\\t-l\end{bmatrix}(-1)^{t-l}q^{\binom{t-l}{2}}\left(\sum_{i=0}^{l}(q^{n})^{i}q^{\binom{l-i}{2}}\begin{bmatrix}l\\i\end{bmatrix}(-q^{s})^{(l-i)}\right)\\
&=\sum_{l=0}^{t}\begin{bmatrix}m-s\\l\end{bmatrix}\begin{bmatrix}s\\t-l\end{bmatrix}(-1)^{t-l}q^{\binom{t-l}{2}}\left(\prod_{i=0}^{l-1}(q^{n}-q^{i+s})\right)\\
&=\sum_{l=0}^{t}\begin{bmatrix}m-s\\l\end{bmatrix}\begin{bmatrix}s\\t-l\end{bmatrix}(-1)^{t-l}q^{\binom{t-l}{2}+sl}\left(\prod_{i=0}^{l-1}(q^{n-s}-q^{i})\right),
\end{split}
\end{eqnarray*}
as desired.
\end{proof}

\setlength{\parindent}{2em}
Proposition 5.1 is established in order to give an analogue of Theorem 5.1 and Corollary 5.2 for codes obtained from rank partitions. Computations for several special cases suggest that such an analogue does not exist in general. However, from either (2.6) or Proposition 5.1, we derive the following result for matrix spaces with $2$ rows and $n$ columns for all $n\geqslant2$.

\setlength{\parindent}{0em}
\begin{theorem}
Let $n\in\mathbb{Z}^{+}$ with $n\geqslant2$, $Y=\Mat_{(2,n)}(\mathbb{F})$, and let $B=\{\beta\in Y\mid\rank(\beta)=1\}$, $D=\{\beta\in Y\mid\rank(\beta)=2\}$. Then, the following two statements hold true:

{\bf{(1)}}\,\,$\mathcal{C}_{(\mathbb{F},Y)}(B)$ is a minimal two-weight code with $|B|=(q^{n}-1)(q+1)$ and $\dim_{\mathbb{F}}(\mathcal{C}_{(\mathbb{F},Y)}(B))=2n$. More precisely, for any $\alpha\in Y-\{0\}$,
\begin{equation}
\begin{split}
\frac{\wt(\langle\alpha,\beta\rangle\mid\beta\in B)}{q-1}=\begin{cases}
q^{n},&\alpha\in B;\\
q^{n}+q^{n-1},&\alpha\in D;
\end{cases}
\end{split}
\end{equation}

{\bf{(2)}}\,\,$\mathcal{C}_{(\mathbb{F},Y)}(D)$ is a two-weight code with $|D|=(q^{n}-1)(q^{n}-q)$ and $\dim_{\mathbb{F}}(\mathcal{C}_{(\mathbb{F},Y)}(D))=2n$. More precisely, for any $\alpha\in Y-\{0\}$,
\begin{equation}
\begin{split}
\frac{\wt(\langle\alpha,\beta\rangle\mid\beta\in D)}{q-1}=\begin{cases}
q^{2n-1}-q^{n},&\alpha\in B;\\
q^{2n-1}-q^{n}-q^{n-1},&\alpha\in D.
\end{cases}
\end{split}
\end{equation}
In addition, if $(n,q)\neq(2,2)$, then $\mathcal{C}_{(\mathbb{F},Y)}(D)$ is $(n-1)$-minimal.
\end{theorem}

\begin{proof}
It is well-known that $|B|=(q^{n}-1)(q+1)$, $|D|=(q^{n}-1)(q^{n}-q)$ and $\langle B\rangle_{\mathbb{F}}=\langle D\rangle_{\mathbb{F}}=Y$. Next, via some straightforward computation, (5.2) and (5.3) follow from Proposition 5.1 and (4.17). Finally, the minimality of the codes follows from (5.2), (5.3) and Lemma 2.3.
\end{proof}

\subsection{Two-weight codes from multiplicative subgroups of finite fields}

\setlength{\parindent}{2em}
Two-weight codes from multiplicative subgroups of finite fields have been studied using quadratic forms in [12, Section 9] and more recently have been constructed using Weil sums in \cite{15,16}. In this subsection, we revisit these codes from a partition perspective, and we begin with the following definition.

\begin{definition}
Let $\mathbb{F}$ be a finite field, $\chi$ be a non-trivial additive character of $\mathbb{F}$, and let $D$ be a multiplicative subgroup of $\mathbb{F}$. We say that the pair $(D,\chi)$ is self-dual in $\mathbb{F}$ if there exists $v\in\mathbb{C}$ such that $\sum_{b\in D}\chi(tb)=v$ for all $t\in (\mathbb{F}-\{0\})-D$.
\end{definition}

Following Definition 5.1, define the non-degenerate pairing $f:\mathbb{F}\times\mathbb{F}\longrightarrow\mathbb{C}^{\ast}$ as $f(a,b)=\chi(ab)$. If $D\subsetneqq\mathbb{F}-\{0\}$ and $(D,\chi)$ is self-dual in $\mathbb{F}$, then $\Gamma\triangleq\{\{0\},D,(\mathbb{F}-\{0\})-D\}$ is a reflexive partition of $(\mathbb{F},+)$ and equals the left dual partition with respect to $f$ of itself, i.e., $\Gamma$ is a \textit{self-dual partition with respect to $f$} (see [25, Definition 1.2]). So, in this sense, we call $(D,\chi)$ self-dual in $\mathbb{F}$.

The property of self-duality can be characterized via Gaussian Sums. Recall that if $\mathbb{F}$ is a finite field, $\psi$ is a multiplicative character of $\mathbb{F}$ and $\chi$ is an additive character of $\mathbb{F}$, then the Gaussian Sum is defined as $G_{\mathbb{F}}(\psi,\chi)\triangleq\sum_{c\in\mathbb{F}-\{0\}}\psi(c)\chi(c)$ (see [32, Section 5.2]); in addition, for any $D\subseteq\mathbb{F}-\{0\}$, let $\delta(\mathbb{F},D)$ denote the set of all the non-trivial multiplicative characters of $\mathbb{F}$ with $D\subseteq \ker(\psi)$.

\setlength{\parindent}{0em}
\begin{proposition}
Let $\mathbb{F}$ be a finite field with $|\mathbb{F}|=q$, $\chi$ be a non-trivial additive character of $\mathbb{F}$, $D$ be a proper multiplicative subgroup of $\mathbb{F}-\{0\}$, $J\triangleq\delta(\mathbb{F},D)$, $u\triangleq\sum_{b\in D}\chi(b)$, $v\in\mathbb{C}$, $z\triangleq-1-\frac{q-1}{|D|}v$. Then, the following two statements hold true:

{\bf{(1)}}\,\,$\sum_{b\in D}\chi(tb)=v$ for all $t\in (\mathbb{F}-\{0\})-D$ if and only if $G_{\mathbb{F}}(\psi,\chi)=z$ for all $\psi\in J$;

{\bf{(2)}}\,\,Suppose that either $q$ or $|D|$ is even, and $\sum_{b\in D}\chi(tb)=v$ for all $t\in (\mathbb{F}-\{0\})-D$. Then, there exists $\pi\in\{1,-1\}$ such that $u=\frac{|D|}{\pi\sqrt{q}+1}-\pi\sqrt{q}$, $v=\frac{|D|}{\pi\sqrt{q}+1}$, and $G_{\mathbb{F}}(\psi,\chi)=-\pi\sqrt{q}$ for all $\psi\in J$.
\end{proposition}

\begin{proof}
{\bf{(1)}}\,\,First, we prove the ``only if'' part. Note that $-1=\sum_{c\in\mathbb{F}-\{0\}}\chi(c)=u+(\frac{q-1}{|D|}-1)v$. Let $T$ be a complete system of representatives of $D$ in $\mathbb{F}-\{0\}$ with $1_{\mathbb{F}}\in T$, and let $\psi\in J$. Then, from $\sum_{t\in T}\psi(t)=0$, we deduce that
$$G_{\mathbb{F}}(\psi,\chi)=\sum_{t\in T}\psi(t)\left(\sum_{b\in D}\chi(tb)\right)=\left(\sum_{t\in T-\{1_{\mathbb{F}}\}}\psi(t)v\right)+u=-v-1-\left(\frac{q-1}{|D|}-1\right)v=z,$$
as desired. Next, we prove the ``if'' part. For any $t\in(\mathbb{F}-\{0\})-D$, by [32, Theorem 5.30], we have
$$\frac{q-1}{|D|}\sum_{b\in D}\chi(tb)=-1+\sum_{\psi\in J}\overline{\psi(t)}G_{\mathbb{F}}(\psi,\chi)=\left(\sum_{\psi\in J}\overline{\psi(t)}\right)z-1=-z-1,$$
which further establishes the ``if'' part.

{\bf{(2)}}\,\,Note that $-1_{\mathbb{F}}\in D$, the desired result follows from Corollary 3.2 and (1).
\end{proof}

\setlength{\parindent}{2em}
We give some examples for Definition 5.1 and Proposition 5.2.

\setlength{\parindent}{0em}
\begin{example}
{\bf{(1)}}\,\,Let $\mathbb{F}$ be a finite field with $|\mathbb{F}|=q$, $q$ odd, $D=\{z^{2}\mid z\in\mathbb{F},z\neq0\}$, and let $\chi$ be a non-trivial additive character of $\mathbb{F}$. Then, $\sum_{b\in D}\chi(tb)=-1-\sum_{b\in D}\chi(b)$ for all $t\in (\mathbb{F}-\{0\})-D$, and hence $(D,\chi)$ is self-dual in $\mathbb{F}$.

{\bf{(2)}}\,\,Let $q$ be a prime power, $\mathbb{E}$ be a finite field with $|\mathbb{E}|=q^{2}$, $\mathbb{F}$ be the subfield of $\mathbb{E}$ with $|\mathbb{F}|=q$, $\chi$ be a non-trivial additive character of $\mathbb{F}$, and let $\sigma\in\Hom_{\mathbb{F}}(\mathbb{E},\mathbb{F})$ with $\ker(\sigma)=\mathbb{F}$. Then, for any $t\in \mathbb{E}-\mathbb{F}$, we have $\sum_{b\in\mathbb{F}-\{0\}}(\chi\circ\sigma)(tb)=\sum_{b\in\mathbb{F}-\{0\}}\chi(\sigma(t)b)=\sum_{c\in\mathbb{F}-\{0\}}\chi(c)=-1$, and hence $(\mathbb{F}-\{0\},\chi\circ\sigma)$ is self-dual in $\mathbb{E}$. Furthermore, Proposition 5.2 implies that $G_{\mathbb{F}}(\psi,\chi)=q$ for all $\psi\in\delta(\mathbb{E},\mathbb{F}-\{0\})$, which recovers the Stickelberger's Theorem [32, Theorem 5.16].

{\bf{(3)}}\,\,Let $\mathbb{F}$ be a finite field with $|\mathbb{F}|=q$, $m\in\mathbb{Z}^{+}$ with $m\mid(q-1)$, $D=\{c^{m}\mid c\in\mathbb{F},c\neq0\}$, and let $\chi$ be a non-trivial additive character of $\mathbb{F}$. Let $s\in\mathbb{Z}^{+}$, $\mathbb{E}$ be a finite field extension of $\mathbb{F}$ with $|\mathbb{E}|=q^{s}$, $g:\mathbb{E}\longrightarrow\mathbb{F}$ denote the trace map, and let $Q=\{c^{m}\mid c\in\mathbb{E},c\neq0\}$. We show that if $z\in\mathbb{C}$ and $G_{\mathbb{F}}(\psi,\chi)^{s}=z^{s}$ for all $\psi\in\delta(\mathbb{F},D)$, then $G_{\mathbb{E}}(\lambda,\chi\circ g)=(-1)^{s-1}z^{s}$ for all $\lambda\in\delta(\mathbb{E},Q)$, and hence $(Q,\chi\circ g)$ is self-dual in $\mathbb{E}$ by Proposition 5.2. Indeed, for any $\lambda\in\delta(\mathbb{E},Q)$, there exists $\psi\in\delta(\mathbb{F},D)$ such that $\lambda(c)=\psi(c^{(q^{s}-1)/(q-1)})$ for all $c\in\mathbb{E}-\{0\}$; moreover, the Davenport-Hasse theorem (see [32, Theorem 5.14]) implies that $G_{\mathbb{E}}(\lambda,\chi\circ g)=(-1)^{s-1}G_{\mathbb{F}}(\psi,\chi)^{s}=(-1)^{s-1}z^{s}$, as desired. In particular, if $(D,\chi)$ is self-dual in $\mathbb{F}$, then $(Q,\chi\circ g)$ is self-dual in $\mathbb{E}$.
\end{example}

\setlength{\parindent}{2em}
We are ready to state and prove the main result of this subsection.

\setlength{\parindent}{0em}
\begin{theorem}
Let $q$ be a prime power, $s\in\mathbb{Z}^{+}$, $\mathbb{E}$ be a finite field with $|\mathbb{E}|=q^{s}$, $\mathbb{F}$ be the subfield of $\mathbb{E}$ with $|\mathbb{F}|=q$, $g\in\Hom_{\mathbb{F}}(\mathbb{E},\mathbb{F})$ with $g\neq0$, $\chi$ be a non-trivial additive character of $\mathbb{F}$, $Q$ be a proper multiplicative subgroup of $\mathbb{E}-\{0\}$ such that $\mathbb{F}-\{0\}\subseteq Q$ and $(Q,\chi\circ g)$ is self-dual in $\mathbb{E}$, $c\triangleq s/2$, and let $\pi\in\{1,-1\}$ such that $v\triangleq\frac{|Q|}{\pi q^{c}+1}=\sum_{b\in Q}\chi(g(tb))$ for all $t\in (\mathbb{E}-\{0\})-Q$. Fix $M\subseteq\mathbb{E}-\{0\}$ such that $wb\in M$ for all $w\in M$, $b\in Q$. Then, for any $a\in \mathbb{E}-\{0\}$,
\begin{equation}
\begin{split}
\frac{\wt(g(ab)\mid b\in M)}{q-1}=\begin{cases}
q^{c-1}\left(\frac{|M|}{q^{c}+\pi}+\pi\right),&a^{-1}\in M;\vspace*{2mm}\\
\frac{q^{c-1}\cdot|M|}{q^{c}+\pi},&a^{-1}\not\in M.
\end{cases}
\end{split}
\end{equation}
Moreover, the following two statements hold true:

{\bf{(1)}}\,\,If $\emptyset\subsetneqq M\subsetneqq\mathbb{E}-\{0\}$, $\pi=-1$ and $|M|\neq q^{c}-1$, then $\mathcal{C}_{(\mathbb{F},\mathbb{E})}(M)$ is an $s$-dimensional two-weight code over $\mathbb{F}$; in addition, $\mathcal{C}_{(\mathbb{F},\mathbb{E})}(M)$ is $r$-minimal for any $r\in\mathbb{N}$ with $\frac{|M|}{q^{c}-1}>q^{r}$;

{\bf{(2)}}\,\,If $\emptyset\subsetneqq M\subsetneqq\mathbb{E}-\{0\}$ and $\pi=1$, then $\mathcal{C}_{(\mathbb{F},\mathbb{E})}(M)$ is an $s$-dimensional two-weight code over $\mathbb{F}$; in addition, $\mathcal{C}_{(\mathbb{F},\mathbb{E})}(M)$ is $r$-minimal for any $r\in\mathbb{N}$ with $\frac{|M|}{q^{c}+1}\geqslant q^{r}$.
\end{theorem}

\begin{proof}
By Proposition 5.2, we have $u\triangleq\sum_{b\in Q}\chi(g(b))=v-\pi q^{c}$. Let $l\triangleq\frac{|M|}{|Q|}$, and let $a\in\mathbb{E}-\{0\}$. Then, $aM$ is the disjoint union of $l$ cosets of $Q$. If $a^{-1}\in M$, then $Q$ is included in these cosets, which implies that $\sum_{b\in M}\chi(g(ab))=(l-1)v+u$; if $a^{-1}\not\in M$, then $Q$ is not included in these cosets, which implies that $\sum_{b\in M}\chi(g(ab))=lv$. This, together with (4.17), further establishes (5.4). Finally, the ``moreover'' part follows from Theorem 4.4.
\end{proof}

\setlength{\parindent}{2em}
Theorem 5.3 and Proposition 5.2 recover some recent results in \cite{15,16} as well as some results in \cite{12,17,35}, as detailed in the following example.

\setlength{\parindent}{0em}
\begin{example}
{\bf{(1)}}\,\,Let $l$ be an odd prime power, $h\in\{l,2l\}$, and suppose that $3$ is a primitive root modulo $h$. Let $s=\phi(l)$ (where $\phi$ is the Euler function), $c=\phi(l)/2$, $\mathbb{E}$ be a finite field with $|\mathbb{E}|=3^{s}$, $\mathbb{P}$ and $\mathbb{F}$ be the subfields of $\mathbb{E}$ with $|\mathbb{P}|=3^{c}$ and $|\mathbb{F}|=3$, $\chi$ be a non-trivial additive character of $\mathbb{F}$, $\sigma\in\Hom_{\mathbb{P}}(\mathbb{E},\mathbb{P})$ with $\ker(\sigma)=\mathbb{P}$, and let $\eta\in\Hom_{\mathbb{F}}(\mathbb{P},\mathbb{F})$ with $\eta\neq0$. By (2) of Example 5.1, $\sum_{b\in\mathbb{P}-\{0\}}(\chi\circ\eta\circ\sigma)(tb)=-1$ for all $t\in\mathbb{E}-\mathbb{P}$. Now let $\Tr:\mathbb{E}\longrightarrow\mathbb{F}$ denote the trace map, $\alpha\in\mathbb{F}$, and let $M=\{x\in\mathbb{E}-\{0\}\mid \Tr(x^{(3^{s}-1)/h})=\alpha\}$. Note that $wb\in M$ for all $w\in M$ and $b\in \mathbb{P}-\{0\}$, by Theorem 5.3, for any $a\in \mathbb{E}-\{0\}$,
\begin{eqnarray*}
\begin{split}
\frac{\wt((\eta\circ\sigma)(ab)\mid b\in M)}{2}=\begin{cases}
3^{c-1}\left(\frac{|M|}{3^{c}-1}-1\right),&a^{-1}\in M;\vspace*{2mm}\\
\frac{3^{c-1}\cdot|M|}{3^{c}-1},&a^{-1}\not\in M.
\end{cases}
\end{split}
\end{eqnarray*}
This, together with the explicit value of $|M|$ derived in \cite{15,16}, further recovers [16, Theorem 4.1] and [15, Theorem 4.2 (a)].

{\bf{(2)}}\,\,Following (2) of Example 5.1, let $k\in\mathbb{Z}^{+}$, $\pi\triangleq(-1)^{k}$, $\mathbb{L}$ be a finite field extension of $\mathbb{E}$ with $|\mathbb{L}|=q^{2k}$, $g:\mathbb{L}\longrightarrow\mathbb{E}$ denote the trace map, and let $P=\{c^{q+1}\mid c\in\mathbb{L},c\neq0\}$. By (2), (3) of Example 5.1, $G_{\mathbb{L}}(\lambda,\chi\circ\sigma\circ g)=(-1)^{k-1}q^{k}$ for all $\lambda\in\delta(\mathbb{L},P)$. Hence by Proposition 5.2, we have $\sum_{b\in P}(\chi\circ\sigma\circ g)(b)=\frac{\pi q^{k}-1}{q+1}-\pi q^{k}$, and $\sum_{b\in P}(\chi\circ\sigma\circ g)(tb)=\frac{\pi q^{k}-1}{q+1}$ for all $t\in(\mathbb{L}-\{0\})-P$, which recovers [35, Theorem 1] and [17, Theorems 1 and 2]. Moreover, let $M\subseteq \mathbb{L}-\{0\}$ such that $wc^{q+1}\in M$ for all $w\in M$ and $c\in \mathbb{L}-\{0\}$. Then, by Theorem 5.3, for any $a\in \mathbb{L}-\{0\}$,
\begin{eqnarray*}
\begin{split}
\frac{\wt((\sigma\circ g)(ab)\mid b\in M)}{q-1}=\begin{cases}
q^{k-1}\left(\frac{|M|}{q^{k}+\pi}+\pi\right),&a^{-1}\in M;\vspace*{2mm}\\
\frac{q^{k-1}\cdot|M|}{q^{k}+\pi},&a^{-1}\not\in M.
\end{cases}
\end{split}
\end{eqnarray*}
Hence $\mathcal{C}_{(\mathbb{F},\mathbb{L})}(M)$ recovers the codes obtained in [12, Theorem 9.1 and Corollary 9.2].
\end{example}


\begin{thebibliography}{99}
\setlength{\itemsep}{0em}
\bibitem[1]{1} G. N. Alfarano, M. Borello, A, Neri, A geometric characterization of minimal codes and their asymptotic performance, \textit{Advances in Mathematics of Communications}, vol. 16, no. 1 (2022), 115-133.
\bibitem[2]{2} F. W. Anderson, K. R. Fuller, \textit{Rings and Categories of Modules} (second edition), Springer, 1992.
\bibitem[3]{3} A. Ashikhmin, A. Barg, Minimal vectors in linear codes, \textit{IEEE Transactions on Information Theory}, vol. 44, no. 5 (1998), 2010-2017.
\bibitem[4]{4} A. Barra, H. Gluesing-Luerssen, MacWilliams extension theorems and the local-global property for codes over Frobenius rings, \textit{Journal of Pure and Applied Algebra}, vol. 219, no. 4 (2015), 703-728.
\bibitem[5]{5} A. Bishnoi, I. Tomon, Explicit constructions of optimal blocking sets and minimal codes, \textit{Combinatorica}, vol. 46: 13 (2026), 20 pages.
\bibitem[6]{6} P. Boyvalenkov, K. Delchev, D. V. Zinoviev, V. A. Zinoviev, On $q$-ary codes with two distances $d$ and $d+1$, \textit{Problems of Information Transmission}, vol. 56 (2020), 33-44.
\bibitem[7]{7} P. Boyvalenkov, K. Delchev, D.V. Zinoviev, V.A. Zinoviev, On two-weight codes, \textit{Discrete Mathematics}. vol. 344 (2021), 112318.

\bibitem[8]{8} E. Byrne, M. Greferath, T. Honold, Ring Geometries, Two-Weight Codes, and Strongly Regular Graphs, \textit{Designs, Codes and Cryptography}, vol. 48 (2008), 1-16.
\bibitem[9]{9} E. Byrne, M. Greferath, M. E. O'Sullivan, The linear programming bound for codes over finite Frobenius rings,  \textit{Designs, Codes and Cryptography}, vol. 42 (2007), 289-301.
\bibitem[10]{10} E. Byrne, M. Kiermaierb, A. Sneyda, Properties of codes with two homogeneous weights, \textit{Finite Fields and Their Applications}, vol. 18 (2012), 711-727.
\bibitem[11]{11} E. Byrne, A. Sneyd, Two-weight codes, graphs and orthogonal arrays, \textit{Designs, Codes and Cryptography}, vol. 79 (2016), 201-217.
\bibitem[12]{12} R. Calderbank, W. M. Kantor, the geometry of two-weight codes, \textit{Bulletin of the London Mathematical Society}, vol. 18, no. 2 (1986), 97-122.
\bibitem[13]{13} H. Chabanne, G. Cohen, A. Patey, Towards secure two-party computation from the Wire-Tap Channel, \textit{16th International Conference on Information Security and Cryptology}, 2014, 34-46.
\bibitem[14]{14} H. Chen, Xu. Pan, C. Xie, $t$-fold $s$-blocking sets and $s$-minimal codes, arXiv: 2512.09457v1, 2025.
\bibitem[15]{15} K. Cheng, A class of ternary codes with few weights, \textit{Designs, Codes and Cryptography}, vol. 93 (2025), 2395-2414.
\bibitem[16]{16} K. Cheng, S. Gao, On binomial Weil sums and an application, \textit{Cryptography and Communications}, vol. 17 (2025), 1173-1190.
\bibitem[17]{17} R. S. Coulter, Explicit evaluations of some Weil sums, \textit{ACTA ARITHMETICA}, LXXXIII.3 (1998), 241-251.
\bibitem[18]{18} PH. Delsarte, Weights of linear codes and strongly regular normed spaces, \textit{Discrete Mathematics}, vol. 3 (1972), 47-64.
\bibitem[19]{19} P. Delsarte, An algebraic approach to the association schemes of coding theory, \textit{Philips Research Reports Supplements}, No. 10, 1973.
\bibitem[20]{20} K. Ding, C. Ding, A Class of two-weight and three-weight codes and their applications in secret sharing, \textit{IEEE Transactions on Information Theory}, vol. 61, no. 11 (2015), 5835-5842.

\bibitem[21]{21} H. Gluesing-Luerssen, Partitions of Frobenius rings induced by the homogeneous weight, \textit{Advances in Mathematics of Communications}, vol. 8, no. 2 (2014), 191-207.
\bibitem[22]{22} H. Gluesing-Luerssen, Fourier-Reflexive partitions and MacWilliams identities for additive codes, \textit{Designs, Codes and Cryptography}, vol. 75, no. 3 (2015), 543-563.
\bibitem[23]{23} H. Gluesing-Luerssen, The homogeneous weight partition and its character-theoretic dual, \textit{Designs, Codes and Cryptography}, vol. 79 (2016), 47-61.
\bibitem[24]{24} H. Gluesing-Luerssen, T. Pllaha, Extension theorems for various weight functions over Frobenius bimodules, \textit{Journal of Algebra and Its Applications}, vol. 17, no. 3 (2018).
\bibitem[25]{25} H. Gluesing-Luerssen, A. Ravagnani, Partitions of Matrix Spaces With an Application to $q$-Rook Polynomials, \textit{European Journal of Combinatorics}, vol. 89, no. 3 (2020), 103-120.
\bibitem[26]{26} M. Greferath, S. E. Schmidt, Finite-ring combinatorics and MacWilliams' equivalence theorem, \textit{Journal of Combinatorial Theory, Series A}, vol. 92 (2000), 17-28.
\bibitem[27]{27} T. Honold, Characterization of finite Frobenius rings, \textit{Archiv der Mathematik}, vol. 76 (2001), 406-415.
\bibitem[28]{28} T. Honold, The geometry of homogeneous two-weight codes, arXiv: 1401.7414v1.
\bibitem[29]{29} J. Y. Hyun, Z. Hu, Recursive construction of projective two-weight linear codes, \textit{Finite Fields and Their Applications}, 110 (2026), 102751.
\bibitem[30]{30} D. Huang, Q. Liao, S. Mesnager, G. Tang, H. Yan, A Structural Theory of Linear Codes from Weight Functions: Constructions, Geometry and Applications, \textit{IEEE Transactions on Information Theory}, DOI: 10.1109/TIT.2026.3742840.



\bibitem[31]{31} I. Landjev, A. Rousseva, L. Storme, On linear codes of almost constant weight and the related arcs, \textit{Comptes rendus de l' Acade'mie bulgare des Sciences}, vol. 72, no. 12 (2019), 1626-1633.
\bibitem[32]{32} R. Lidl, H. Niederreiter, \textit{Finite fields} (second edition), Cambridge University Press, 1997.
\bibitem[33]{33} S.L. Ma, A survey of partial difference sets, \textit{Designs, Codes and Cryptography}, vol. 4 (1994), 221-261.
\bibitem[34]{34} J. L. Massey, Minimal codewords and secret sharing, in Proc. 6th Joint Swedish-Russian Workshop on Information Theory (M\"{o}lle, Sweden, 1993), 246-249.
\bibitem[35]{35} M. J. Moisio, A note on evaluations of some exponential sums, \textit{ACTA ARITHMETICA}, XCIII.2 (2000), 117-119.
\bibitem[36]{36} K. Momihara, Pure Gauss sums and skew Hadamard difference sets, \textit{Finite Fields and Their Applications}, 77 (2022), 101932.
\bibitem[37]{37} P. Morandi, \textit{Field and Galois Theory (second edition)}, Springer-Verlag New York, USA (1996).
\bibitem[38]{38}
A. Ravagnani, Duality of codes supported on regular lattices, with an application to enumerative combinatorics, \textit{Designs, Codes and Cryptography}, vol. 86, no. 9 (2018), 2035-2063.
\bibitem[39]{39} M. Shi, T. Honold, P. Sol\'{e}, Y. Qiu, R. Wu, Z. Sepasdar, The geometry of two-weight codes over $\mathbb{Z}_{p^m}$, \textit{IEEE Transactions on Information Theory}, vol. 67, no. 12 (2021), 7769-7781.
\bibitem[40]{40} M. Shi, Z. Zhang, P. Sol\'{e}, Two-weight codes and second order recurrences, \textit{Chinese Journal of Electronics}, vol. 28, no. 6 (2019), 1127-1130.
\bibitem[41]{41} P. Stanley, \textit{Enumerative Combinatorics} (second edition), vol. 1, Cambridge University Press, Cambridge (2012).

\bibitem[42]{42} C. Tang, Y. Qiu, Q. Liao, Z. Zhou, Full characterization of minimal linear codes as cutting blocking sets, \textit{IEEE Transactions on Information Theory}, vol. 67, no. 6 (2021), 3690-3700.

\bibitem[43]{43} Y. Wang, X. Cao, G. Luo, MacWilliams identities for additive codes with poset-block metric over Galois rings, \textit{Designs, Codes and Cryptography}, vol. 94:118 (2026), 28 pages.
\bibitem[44]{44} J. A. Wood, Duality for modules over finite rings and applications to coding theory, \textit{American Journal of Mathematics}, vol. 121, no. 3 (1999), 555-575.
\bibitem[45]{45} Y. Xu, H. B. Kan, G. Y. Han, Reflexivity of partitions induced by weighted poset metric and combinatorial metric, \textit{IEEE Transactions on Information Theory}, vol. 69, no. 10 (2023), 6485-6499.
\bibitem[46]{46} Y. Xu, H. B. Kan, G. Y. Han, $r$-Minimal codes with respect to rank metric, \textit{IEEE Transactions on Information Theory}, vol. 71, no. 9 (2025), 6692-6711.
\bibitem[47]{47} J. Zheng, Y. Xu, Y. Chen, H. Kan, G. Han, $r$-Minimal poset codes, arXiv:2607.13520v4.
\bibitem[48]{48} V. A. Zinoviev, T. Ericson, Fourier-invariant pairs of partitions of finite abelian groups and association schemes, \textit{Problems of Information Transmission}, vol. 45, no. 3 (2009), 221-231.
\bibitem[49]{49} F. Zullo, O. Polverino, P. Santonastaso, J. Sheekey, Two-weight rank-metric codes, \textit{IEEE International Symposium on Information Theory (ISIT)}, Greece (2024), DOI: 10.1109/ISIT57864.2024.10619635.





\end{thebibliography}
\end{document}